\documentclass[10pt,twoside]{article}

\usepackage{working-paper}
\usepackage{booktabs,tabularx}
\usepackage{graphicx,placeins}
\usepackage{natbib}
\usepackage{xurl}
\usepackage[hidelinks]{hyperref}

\newtheoremstyle{paperplain}{8pt}{8pt}{\itshape}{}{\bfseries}{.}{0.5em}
  {\thmname{#1}\thmnumber{ #2}\thmnote{\normalfont\space(#3)}}
\newtheoremstyle{paperdefinition}{8pt}{8pt}{\normalfont}{}{\itshape}{.}{0.5em}
  {\thmname{#1}\thmnumber{ #2}\thmnote{\normalfont\space(#3)}}
\theoremstyle{paperplain}
\newtheorem{theorem}{Theorem}
\newtheorem{proposition}[theorem]{Proposition}
\newtheorem{lemma}[theorem]{Lemma}
\newtheorem{corollary}[theorem]{Corollary}
\theoremstyle{paperdefinition}
\newtheorem{assumption}{Assumption}

\allowdisplaybreaks[1]

\renewcommand{\WorkingPaperShortTitle}{Liquidity Commitments and Strategic Settlement}
\title{Liquidity Commitments and Strategic Settlement\\in Financial Networks}
\author{Hicham El Kaissi\thanks{University of Kent, Canterbury, United Kingdom. Corresponding author. E-mail: \href{mailto:h.el-kaissi@kent.ac.uk}{h.el-kaissi@kent.ac.uk}}}
\date{}
\hypersetup{pdftitle={Liquidity Commitments and Strategic Settlement in Financial Networks},pdfauthor={Hicham El Kaissi}}

\begin{document}
\maketitle
\begin{abstract}
Shortfalls in incoming interbank payments drain liquidity and raise precautionary reserves, allowing a settlement freeze alongside feasible full repayment. We study how much capacity eliminates freezes while preserving ordinary self-insurance. At fixed caps, a canonical entitlement uniquely implements full payment whenever any admissible continuous schedule can, even under nonmonotone responses. Contract design reduces to capacity allocation. A sharp spectral test identifies when the canonical contract eliminates the critical affine freeze. Passing it at a least-cost affine boundary allocation guarantees strict savings. Savings are generic in a dense-network regime and reach 11.4\% and 16.4\% in sterling benchmarks, the latter at a positive usage charge. At zero prices, a linear programme gives the reserve-preserving capacity infimum for heterogeneous directed cycles with a single amplifying hub, allowing positive confidence sensitivity at every bank. Under a reserve condition, a sharp test identifies when incremental-risk eligibility raises the threshold and requires support beyond the hub's immediate debtor.
\par\vspace{6pt}
{\small (JEL C72, D85, G21, G28)\par}
\vspace{2pt}
{\normalfont\footnotesize\textit{Keywords:} Financial networks, Liquidity commitments, Contract design,
Strategic repayment, Coordination failure\par}
\end{abstract}

\section{Introduction}\label{sec:I}
Shortfalls in incoming interbank payments reduce settlement liquidity and raise banks' desired precautionary reserves. In the settlement model of \hyperlink{bib:elkaissi2026}{El Kaissi (2026)}, these effects reinforce one another and can sustain a freeze even when full payment is feasible. Contract design changes that outcome at a given cap. In Section~\ref{sec:V.C}, a canonical schedule makes full early payment unique with a \pounds 17m cap and a usage charge of 0.4 basis points. Under the same terms, the best affine schedule admits an equilibrium in which Bank A pays nothing early and Bank B pays \pounds 14.7m.

The provider must reserve capacity before settlement even though the facility stays undrawn at full payment. Each bank's entitlement depends on its incoming payment shortfall, and a reserve floor preserves ordinary self-insurance. Banks choose early repayments before the funding event. Deferred principal and contractual late interest fall due at final settlement. Full early payment weakly improves every active bank's debtor-side payoff relative to a lower baseline equilibrium, with a strict gain for banks receiving less than their full incoming payments at that equilibrium. A standing facility commits to the same terms across resource positions. We compare commitment infima across contract classes and measure how eligibility changes the cost and allocation of support.

For a given vector of caps, testing the canonical schedule determines whether any admissible continuous contract uniquely implements full payment, even when alternatives induce nonmonotone repayment responses. The canonical schedule offers the smaller of the committed cap and the entitlement that neutralises the increase in desired reserves. This reduces contract design exactly to capacity allocation (\hyperlink{th:theorem6}{Theorem 6}).

Flexible entitlements can make more of the same commitment available at the partial-payment profile that sustains a freeze. At zero usage prices, an exact spectral test determines when the canonical schedule eliminates that freeze at the affine implementation boundary (\hyperlink{th:theorem8}{Theorem 8}). If the test holds at a least-cost affine boundary allocation, the canonical commitment infimum is strictly below the infimum over the entire affine class (\hyperlink{th:theorem9}{Theorem 9}). For fixed positive reservation weights, the condition holds generically in a specified dense-network regime (\hyperlink{th:corollary10}{Corollary 10}). Sparse directed cycles admit open families with strict savings.

Eligibility can raise the commitment budget and change who receives support. At zero usage prices, \hyperlink{th:theorem13}{Theorem 13} gives a compact linear programme for the reserve-preserving capacity infimum in heterogeneous directed cycles with a single amplifying hub. Confidence sensitivity can be positive at every bank. When the most effective recipient's baseline reserve exceeds the required relaxed support, eligibility raises the threshold exactly when that support exceeds its incremental-risk entitlement at the critical freeze. Near the relaxed infimum, support concentrates on the hub's immediate debtor. The eligibility cost can arise with strictly positive full-payment surpluses.

At zero usage prices, a facility that covers only verifiable incremental funding need preserves private exposure to ordinary funding risk. \hyperlink{th:proposition19}{Proposition 19} derives the reserve floor and the same canonical implementation problem over continuous eligible-coverage rules. For general networks with a certified zero-price saving, \hyperlink{th:corollary12}{Corollary 12} gives closed-form bounds on the usage prices that preserve it. For an asymmetric two-bank case with exponential funding needs, \hyperlink{th:corollary14}{Corollary 14} gives exact capacity infima at every regular price.

\paragraph{Related literature.}
Research on payment timing and precautionary gridlock includes \hyperlink{bib:bech2003}{Bech and Garratt (2003)}, \hyperlink{bib:afonso2011}{Afonso and Shin (2011)} and \hyperlink{bib:nellen2019}{Nellen (2019)}. \hyperlink{bib:afonso2022}{Afonso et al. (2022)} document the sensitivity of outgoing payments to receipts. Proportional penalties also feature in strategic partial default (\hyperlink{bib:goodhart2006}{Goodhart et al. 2006}). Credible guarantees can prevent gridlock without being used (\hyperlink{bib:freixas2000}{Freixas et al. 2000}). Contingent liquidity can neutralise adverse sentiments while preserving good-state funding conditions (\hyperlink{bib:ari2017}{Ari 2017}, Section 6.2). Standing facilities affect liquidity holdings (\hyperlink{bib:nather2019}{N\"ather 2019}, \hyperlink{bib:bucher2020}{Bucher et al. 2020} and \hyperlink{bib:sundaresan2024}{Sundaresan and Xiao 2024}). Welfare foundations for incentive-preserving support appear in \hyperlink{bib:martin2006}{Martin (2006)} and \hyperlink{bib:grochulski2019}{Grochulski and Zhang (2019)}. \hyperlink{bib:elkaissi2026}{El Kaissi (2026)} characterises strategic payment freezes and studies purchases of deferred claims after early settlement. We design liquidity commitments before settlement that make full early payment unique while preserving ordinary self-insurance. The recipient's incoming payment shortfall determines its credit entitlement at the funding event.

Clearing models (\hyperlink{bib:eisenberg2001}{Eisenberg and Noe 2001} and \hyperlink{bib:rogers2013}{Rogers and Veraart 2013}), default-set analysis (\hyperlink{bib:houy2020}{Houy et al. 2020}) and network-based liquidity policy (\hyperlink{bib:denbee2021}{Denbee et al. 2021}) address related allocation problems. \hyperlink{bib:jackson2024}{Jackson and Pernoud (2024)} minimise capital interventions that restore solvency in the worst equilibrium and obtain exact results for selected cycle structures. \hyperlink{bib:allouch2023}{Allouch et al. (2023)} study strategic storage and default coordination, with network-guided seed interventions and central-counterparty netting. \hyperlink{bib:bertschinger2020}{Bertschinger et al. (2020)} study strategic creditor allocation of maximal feasible payments, including centrally assigned rules yielding efficient strong equilibria. Contingent financial claims and continuous clearing maps are analysed by \hyperlink{bib:banerjee2019}{Banerjee and Feinstein (2019)}.

\hyperlink{bib:massai2022}{Massai et al. (2022)} study the clipped-affine class and the Perron-ray structure at its critical boundary. Our criterion characterises when the canonical contract removes that equilibrium ray. It yields a strict budget saving when it holds at a least-cost affine boundary allocation. Endogenous feasibility and complementary incentives connect the baseline to \hyperlink{bib:kukushkin2013}{Kukushkin (2013)} and monotone-game methods (\hyperlink{bib:topkis1979}{Topkis 1979} and \hyperlink{bib:milgrom1990}{Milgrom and Roberts 1990}). The contract-design results identify how the entitlement schedule and the eligibility rule affect the optimised capacity budget and which banks receive support.

\section{The settlement and reserve game}\label{sec:II}
\subsection{Obligations, resources and settlement timing}\label{sec:II.A}
Let $\mathcal N$ be the finite set of institutions. The matrix $L\geq 0$ satisfies $L_{ii}=0$, and $L_{ij}$ is the fixed contractual amount owed by debtor $i$ to creditor $j$ in the settlement window. It includes previously accrued contractual interest. Put
\begin{equation}\label{eq:orig1}
\bar p_i=\sum_j L_{ij},\qquad \mathcal A=\{i:\bar p_i>0\},\qquad n=|\mathcal A|>0.
\end{equation}
Each active debtor chooses a date-0 repayment fraction $s_i\in[0,1]$ and pays $p_i=\bar p_i s_i$ pro rata. Institutions outside $\mathcal A$ are pure creditors and make no payments. Define incoming payments, contractual claims and missing inflows by
\begin{equation}\label{eq:orig2}
z_i(s_{-i})=\sum_{j\in\mathcal A}L_{ji}s_j,\qquad \bar z_i=\sum_{j\in\mathcal A}L_{ji},\qquad \Delta_i=\bar z_i-z_i\geq0.
\end{equation}
Since $L_{ii}=0$, these quantities are independent of the bank's own action. Net liquid resources $e_i\in\mathbb R$ are measured after senior outside obligations and exclude the late-interest pledge in Section~\ref{sec:II.B}. Available date-0 cash, retained cash and the feasible interval are
\begin{align}\label{eq:orig3}
a_i(s_{-i})&=[e_i+z_i(s_{-i})]^+,& R_i&=a_i-\bar p_i s_i,\\\label{eq:orig4}
\mathcal S_i(s_{-i})&=[0,\Phi_i(s_{-i})],& \Phi_i(s_{-i})&=\min\{1,a_i/\bar p_i\}.
\end{align}
The benchmark $\Phi$ requires maximal feasible settlement. For $e\geq0$ it is the Eisenberg--Noe proportional-clearing map in repayment fractions. With signed net resources it is an adapted maximal-feasible benchmark. A negative $e_i+z_i$ gives no cash for modelled creditors; the residual outside shortfall is not allocated within this game.

Banks choose early payments simultaneously at date 0, with $L$, $e$ and preference primitives common knowledge. The funding shock remains unrealised. A state-specific facility is contracted after $e$ is known. A standing facility is committed earlier, with terms that apply to every realised $e$. Both arrangements give a settlement subgame with complete information.

\begin{center}
\small
\begin{tabularx}{\linewidth}{@{}>{\raggedright\arraybackslash}p{0.22\linewidth}>{\raggedright\arraybackslash}X@{}}
\toprule
Stage & Event\\
\midrule
Commitment & The provider fixes capacity, price and entitlement rules before banks choose payments.\\
Early settlement & Banks simultaneously choose repayments; incoming shortfalls become verifiable.\\
Interim funding & The need is realised and eligible credit becomes available. Cash used to meet the temporary funding need is restored and facility principal is repaid before the final cut-off.\\
Final settlement & Principal and pledged late interest fall due at date 1. Appendix~\ref{app:D} gives the settlement accounts.
\\
\bottomrule
\end{tabularx}
\end{center}
Funding premia are charged outside the terminal principal account. If deferred principal fell due at the interim funding event, reserves net of that obligation would be independent of the early payment choice.

\subsection{Funding risk and the private objective}\label{sec:II.B}
\begin{assumption}[Interim funding need]\hypertarget{th:assumption1}{}
Conditional on counterparty payments, bank $i$ faces
\begin{equation}\label{eq:orig5}
\Lambda_i=\kappa_iY_i,\qquad \kappa_i=\omega_i+\psi_i\Delta_i,\qquad \omega_i>0,\ \psi_i\geq0.
\end{equation}
The normalised nonnegative shock $Y_i$ has a continuous, strictly decreasing survival function $\bar G_i$ on $[0,\infty)$, with $\bar G_i(0)=1$ and a limit of zero at infinity. The distribution has a continuous strictly positive density and a finite mean. Its law does not otherwise depend on payment choices.
\end{assumption}
\setcounter{theorem}{1}

Incoming shortfalls can raise interim funding needs through refinancing pressure or withdrawals. The reduced-form coefficient $\psi_i$ measures this sensitivity of the funding scale. Funding shocks may be correlated across banks. The conditional-mean pass-through is
\begin{equation}\label{eq:orig6}
\eta_i=\frac{\partial\mathbb E[\Lambda_i\mid s_{-i}]}{\partial\Delta_i}=\psi_i\mathbb E[Y_i].
\end{equation}
Following \hyperlink{bib:elkaissi2026}{El Kaissi (2026)}, the total marginal cost of deferral is $\delta_i=d_i^{\mathrm{priv}}+k_i^{\mathrm{late}}>0$ and is fixed across repayment profiles. The first term captures the private loss of continuation value net of any carry benefit. The second is contractual late interest per unit, $k_i^{\mathrm{late}}=r_i^{\mathrm{late}}\tau_i^d$, at a simple annual rate $r_i^{\mathrm{late}}\geq0$ over $\tau_i^d>0$ years. Before date 0 the debtor pledges cash $C_i^{\mathrm{pledge}}\geq k_i^{\mathrm{late}}\bar p_i$ in a separate account to fund interest even under complete deferral. With $\chi_i>0$ the marginal cost of funding a shortfall, the bank maximises its net debtor-side payoff
\begin{equation}\label{eq:orig7}
U_i(s_i,s_{-i})=-\chi_i\mathbb E[(\kappa_iY_i-R_i)^+\mid s_{-i}]-\delta_i\bar p_i(1-s_i),\qquad s_i\in S_i(s_{-i}).
\end{equation}
Expected penalties for terminal principal default are constant in the bank's own early payment under the cash-accounting convention of Appendix~\ref{app:D}.

% Reconstructed from source PDF pages 6--11; equation numbers are retained.
% This file begins mid-paragraph sequence and ends immediately after \hyperref[eq:orig24]{(24)}.
Proportional non-pecuniary penalties appear in \hyperlink{bib:goodhart2006}{Goodhart et al. (2006, Section~2.7)}. Private discipline and funded interest together give the first unit of arrears a positive marginal cost, which the bank weighs against the insurance value of retained cash. The funding need is temporary, so the bank can use retained cash before deferred principal falls due.

Counterparty payments determine feasible payments, making this a generalised Nash game. The contract analysis holds the total marginal cost $\delta_i$ and unrestricted cash $e_i$ fixed. If a higher contractual late rate increases the funding required for the pledge, it raises the deferral cost and, for fixed gross cash, reduces the cash available for early settlement.

\subsection{The microfounded repayment rule}\label{sec:II.C}
Following \hyperlink{bib:elkaissi2026}{El Kaissi (2026)}, set $c_i=0$ if $\delta_i\geq\chi_i$. Otherwise,
\begin{equation}\label{eq:orig8}
c_i=\bar G_i^{-1}(\delta_i/\chi_i)>0,\qquad h_i=\omega_i c_i,\qquad \nu_i=\psi_i c_i.
\end{equation}
Here $\bar G_i^{-1}$ denotes the inverse survival function. Without a facility, desired reserves are $H_i^0(\Delta)=c_i\kappa_i(\Delta)=h_i+\nu_i\Delta$. Write $\operatorname{clip}_{[0,1]}(t)=\min\{1,\max\{0,t\}\}$, applied componentwise to vectors.

\begin{proposition}[Optimal retention and repayment]\hypertarget{th:proposition2}{}
Under \hyperlink{th:assumption1}{Assumption~1}, each bank has a unique best response,
\begin{equation}\label{eq:orig9}
B_i(s_{-i})=\operatorname{clip}_{[0,1]}\!\left(\frac{e_i+z_i-h_i-\nu_i\Delta_i}{\bar p_i}\right)=\operatorname{clip}_{[0,1]}\!\left(\frac{e_i-h_i-\nu_i\bar z_i+(1+\nu_i)z_i}{\bar p_i}\right).
\end{equation}
For every profile $B_i\leq\Phi_i$. If $\delta_i\geq\chi_i$, the two rules coincide for every profile. If $a_i>0$, the bank withholds a strictly positive amount relative to $\Phi_i$ exactly when
\begin{equation}\label{eq:orig10}
\chi_i\bar G_i\!\left(\frac{[a_i-\bar p_i]^+}{\kappa_i}\right)>\delta_i.
\end{equation}
Where the best response is interior,
\begin{equation}\label{eq:orig11}
\frac{\partial(\bar p_iB_i)}{\partial z_i}=1+\nu_i.
\end{equation}
\end{proposition}

At an interior optimum, the first-order condition is $\chi_i\Pr(\Lambda_i>R_i)=\delta_i$. Thus retention is a quantile choice. Expected marginal funding costs also determine precautionary liquidity in \hyperlink{bib:bucher2020}{Bucher et al. (2020, Lemmas~1--2)}; here the funding law depends on counterparties' settlement. A bank that cannot pay in full can still withhold part of what it could pay: if $0<a_i<\bar p_i$, its mechanical reserve is zero and withholding occurs whenever $\delta_i<\chi_i$. When $a_i\geq\bar p_i$, withholding instead requires that the reserve left by full payment be below the target $H_i^0(\Delta_i)$.

The factor $1+\nu_i$ combines one unit of cash transmission with $\nu_i$ units of released desired retention. At a fixed feasible own action, the accounting derivative $\partial R_i/\partial s_j$ equals $L_{ji}$ for $e_i+z_i>0$ and zero for $e_i+z_i<0$, with a kink at zero if $L_{ji}>0$. A higher counterparty payment expands $S_i$ and lowers $\kappa_i$. The affine response captures both effects.

\subsection{Equilibrium preliminaries and latent fragility}\label{sec:II.D}
Vectors below are indexed by the active debtors. For a vector $u$, write $D_u=\operatorname{diag}(u_i)$; let $I$ be the identity and $\mathbf 0,\mathbf 1$ the all-zero and all-one vectors. Vector inequalities, maxima and positive parts act componentwise, and $\odot$ denotes componentwise multiplication. Define
\begin{equation}\label{eq:orig12}
M_0=D_{\bar p}^{-1}L_{\mathcal A\mathcal A}^{\top},\qquad M=(I+D_\nu)M_0,\qquad g_i=(e_i-h_i-\nu_i\bar z_i)/\bar p_i.
\end{equation}
Equilibrium is $s=B(s)=\operatorname{clip}_{[0,1]}(g+Ms)$; write $\rho$ for spectral radius. The next lemma collects standard saturated-network tools (\hyperlink{bib:massai2022}{Massai et al. 2022}).

\begin{lemma}[Monotone-network preliminaries]\hypertarget{th:lemma3}{}
The equilibrium set is a nonempty complete lattice with least and greatest elements $s^-,s^+$. Iteration from $\mathbf 0$ increases to $s^-$ and iteration from $\mathbf 1$ decreases to $s^+$. Extremal equilibria increase with $e$ and decrease with $h,\nu$, holding the other reduced primitives fixed. If $\rho(M)<1$, equilibrium is unique and best-response iteration converges geometrically from every profile. If multiple equilibria exist, some strongly connected component $C$ has $\rho(M_{CC})\geq1$.
\end{lemma}

The matrix $M_0$ is similar to the transpose of the active relative-liability block. If every active debtor has a chain of obligations to a pure creditor, $\rho(M_0)<1$ and the maximal-feasible clearing map is regular. Strategic amplification can raise $\rho(M)$ above one. The coexistence of full payment and a complete freeze is determined by the resource conditions in \hyperlink{th:lemma4}{Lemma~4}.

\begin{lemma}[Full payment and a freeze]\hypertarget{th:lemma4}{}
Full payment is an equilibrium exactly when $e_i+\bar z_i\geq\bar p_i+h_i$ for all $i$. Zero payment is an equilibrium exactly when $e_i\leq h_i+\nu_i\bar z_i$ for all $i$. Thus both coexist precisely when
\begin{equation}\label{eq:orig13}
\bar p_i-\bar z_i+h_i\leq e_i\leq h_i+\nu_i\bar z_i\qquad(i\in\mathcal A).
\end{equation}
If $\rho(M_0)<1$, full-payment feasibility makes mechanical clearing uniquely $\mathbf 1$, even when the strategic game also satisfies the zero-payment inequalities.
\end{lemma}

Equation~\hyperref[eq:orig13]{(13)} recovers the corner coexistence conditions of \hyperlink{bib:elkaissi2026}{El Kaissi (2026)}. The baseline reserve $h_i$ sets the lower bound for full payment, and $\nu_i\bar z_i$ raises the upper bound for a complete freeze. The implementation tests cover partial freezes as well.

\begin{proposition}[Debtor-side ranking of baseline settlement equilibria]\hypertarget{th:proposition5}{}
Let $U_i^0$ be the net payoff in \hyperref[eq:orig7]{(7)}. For any ordered baseline equilibria $s'\geq s$,
\[
U_i^0(s')\geq U_i^0(s)\qquad(i\in\mathcal A).
\]
If $\mathbf 1$ is a baseline equilibrium, it gives weakly higher debtor-side payoffs at all active banks and a strict gain for each active bank with $z_i(s_{-i})<\bar z_i$. For a Section~\ref{sec:III} facility with the same baseline primitives, zero entitlement at full payment and no reservation fee charged to banks, the debtor-side payoff $U_i^\ell$ satisfies
\[
U_i^\ell(\mathbf 1)=U_i^0(\mathbf 1)\geq U_i^0(s)
\]
for every baseline equilibrium $s$, with the same strictness condition.
\end{proposition}

\hyperlink{th:proposition5}{Proposition~5} extends the debtor-side equilibrium ranking of \hyperlink{bib:elkaissi2026}{El Kaissi (2026)} to the full-payment outcome implemented by the facility. The comparison covers funding and deferral costs, including late interest paid.

\section{Liquidity commitments under a reserve mandate}\label{sec:III}
\subsection{Pricing and the bank's reserve response}\label{sec:III.A}
A provider commits before early settlement to an interim credit entitlement $\ell_i(\Delta_i)$ contingent on verifiable missing incoming payments. It becomes usable only for the later funding event, so it cannot finance the date-0 payment directly. Principal repayment and funding-premium accounting follow the timing in Section~\ref{sec:II}.

The first $\ell_i$ units of a funding shortfall cost $\gamma_i\in[0,\chi_i)$ per unit, and the remainder costs $\chi_i$. For $q\geq0$ define
\begin{equation}\label{eq:orig14}
C_i(q;\ell_i)=\gamma_iq+(\chi_i-\gamma_i)(q-\ell_i)^+.
\end{equation}
The bank replaces the first term in \hyperref[eq:orig7]{(7)} by $-\mathbb E[C_i((\kappa_iY_i-R_i)^+;\ell_i(\Delta_i))]$. The quoted usage price includes any modelled private usage cost. The provider bears the reservation cost outside the bank's payoff. The provider observes incoming settlement shortfalls. Since $L_{ii}=0$, $\Delta_i$ and the bank's entitlement stay fixed under a unilateral deviation.

For a fixed entitlement, marginal reserve value is
\begin{equation}\label{eq:orig15}
F_i(R;\kappa,\ell)=\gamma_i\bar G_i(R/\kappa)+(\chi_i-\gamma_i)\bar G_i((R+\ell)/\kappa).
\end{equation}
For a shortfall $\Delta$ and a fixed available line $\lambda\geq0$, let $H_i^{\mathrm{const}}(\Delta;\lambda)$ be desired retention. It is zero if $F_i(0;\kappa_i(\Delta),\lambda)\leq\delta_i$. Otherwise it is the unique $R>0$ satisfying $F_i(R;\kappa_i(\Delta),\lambda)=\delta_i$. For a schedule $\ell_i$, write $H_i^\ell(\Delta):=H_i^{\mathrm{const}}(\Delta;\ell_i(\Delta))$. Its repayment map has coordinates $B_i^\ell(s)=\operatorname{clip}_{[0,1]}((e_i+z_i-H_i^\ell(\Delta_i))/\bar p_i)$. Constant-line retention is generally nonlinear in $\Delta$.

\subsection{The mandate and the provider's objective}\label{sec:III.B}
For the policy analysis assume $0\leq\gamma_i<\delta_i<\chi_i$ for every active bank. Thus $h_i>0$, including when $\psi_i=0$. Fix a capacity vector $K\geq\mathbf 0$. An admissible schedule for bank $i$ is a continuous function $\ell_i:[0,\bar z_i]\to[0,K_i]$ satisfying
\begin{equation}\label{eq:orig16}
H_i^\ell(\Delta)\geq h_i\qquad\text{for all }\Delta\in[0,\bar z_i].
\end{equation}
Let $\mathcal L(K)$ denote the product class of admissible schedules. The floor applies to the desired target $H_i^\ell$. A cash-constrained bank can retain less than $h_i$.

At zero usage prices, the reserve floor also follows from an eligibility rule. Suppose public credit can cover only the verifiable incremental requirement $\psi_i\Delta_iY_i$, through an entitlement independent of the bank's own payments and reserves. The remaining funding need is at least $\omega_iY_i$, which preserves the baseline desired reserves $h_i$. Full eligible coverage up to capacity gives the canonical repayment response. Capped proportional coverage gives the affine benchmark. Appendix~\ref{app:E} establishes equivalence in implementation and capacity design over the full class of continuous eligible coverage rules. The priced deterministic class uses the explicit reserve floor.

The provider minimises the reservation budget $\sum_i k_iK_i$, where $k_i>0$ is the cost per unit of capacity committed to bank $i$. This budget can represent dedicated liquidity or balance-sheet capacity. The reserve floor defines the provider's eligibility mandate and usage prices are fixed. A posted deterministic schedule ties available credit to each recipient's verified incoming shortfall. For a given cap vector, the zero-price maps use $h_i$, $\nu_i$, exposures and resources.

\hyperlink{th:theorem6}{Theorem~6} also extends to nonlinear funding scales $\kappa_i(\Delta_i)$ as in \hyperlink{bib:elkaissi2026}{El Kaissi (2026)}. If $\kappa_i(0)=\omega_i$ and $\kappa_i$ is continuous and nondecreasing, the neutralising line and the constant-line reserve target are continuous and nondecreasing in shortfalls. The same isotonicity and invariant-interval argument applies. The affine capacity comparisons use \hyperlink{th:assumption1}{Assumption~1}.

\subsection{The canonical entitlement and implementation equivalence}\label{sec:III.C}
Define the neutralising entitlement
\begin{equation}\label{eq:orig17}
\ell_i^N(\Delta)=\kappa_i(\Delta)\bar G_i^{-1}\!\left(\frac{\delta_i-\gamma_i\bar G_i(h_i/\kappa_i(\Delta))}{\chi_i-\gamma_i}\right)-h_i,\qquad C_i^N=\ell_i^N(\bar z_i).
\end{equation}
For $\psi_i=0$, the neutralising line is zero. At cap $K_i$, the canonical schedule and its reserve target are
\begin{equation}\label{eq:orig18}
\ell_i^{K_i}(\Delta)=\min\{K_i,\ell_i^N(\Delta)\},\qquad H_i^{\mathrm{can}}(\Delta;K_i)=\max\{h_i,H_i^{\mathrm{const}}(\Delta;K_i)\}.
\end{equation}
The canonical schedule, with repayment map $B^K$, preserves a reserve target of at least $h_i$.

\begin{theorem}[Canonical contracts and exact capacity reduction]\hypertarget{th:theorem6}{}
Under the regular price regime and \hyperlink{th:assumption1}{Assumption~1}:
\begin{enumerate}
\renewcommand{\labelenumi}{(\roman{enumi})}
\item The schedule $\ell_i^N$ is finite, continuous and nondecreasing, with $\ell_i^N(0)=0$. The canonical contract belongs to $\mathfrak L(K)$ and is its pointwise largest entitlement. Its reserve target and repayment map are given by \hyperref[eq:orig18]{(18)} and
\begin{equation}\label{eq:orig19}
B_i^K(s)=\operatorname{clip}_{[0,1]}\!\left(\frac{e_i+z_i-H_i^{\mathrm{can}}(\Delta_i;K_i)}{\bar p_i}\right).
\end{equation}
The map $B^K$ is continuous and isotone, and weakly dominates the repayment map of every schedule in $\mathfrak L(K)$.
\item Suppose $e_i+\bar z_i\geq\bar p_i+h_i$ for every $i$. Some schedule in $\mathfrak L(K)$ makes $\mathbf 1$ the unique equilibrium if and only if the canonical contract does. Equivalently, implementation by some admissible schedule is possible exactly when $(B^K)^t(\mathbf 0)\to\mathbf 1$.
\item If also $\rho(M_0)<1$, capacities $K=C^N$ implement full payment uniquely. Capacities above $C^N$ are redundant. For any positive reservation weights, design over all admissible continuous schedules has exactly the value
\begin{equation}\label{eq:orig20}
\mathcal C_h=\inf\left\{\sum_i k_iK_i:\mathbf 0\leq K\leq C^N,\ (B^K)^t(\mathbf 0)\longrightarrow\mathbf 1\right\}.
\end{equation}
At full payment, every admissible entitlement and every facility draw is zero state by state.
\end{enumerate}
\end{theorem}

The last implementation implication is stronger than pointwise repayment dominance alone. If the canonical game has a lower fixed point $s\ne\mathbf 1$, every dominated continuous response map sends the order interval $[\mathbf 0,s]$ into itself. Brouwer's theorem then gives an equilibrium of the alternative game inside the interval. The argument covers continuous alternatives with nonmonotone repayment responses. The canonical map is monotone and can be checked by iteration.

A credible backstop commits capacity before settlement and remains undrawn at full payment. Under \hyperlink{th:corollary18}{Corollary~18}'s conditions, zero-price budgets arbitrarily close to $C_h$ from above suffice for unique implementation.

\begin{proposition}[A price limit for neutralisation]\hypertarget{th:proposition7}{}
Fix $\psi_i\bar z_i>0$ and $\delta_i<\chi_i$. Allow $0\leq\gamma_i<\chi_i$, put $\kappa_i^{\max}=\omega_i+\psi_i\bar z_i$ and $\sigma_i=\bar G_i(h_i/\kappa_i^{\max})$. A finite schedule holding desired reserves at $h_i$ at every shortfall exists exactly when $\gamma_i\sigma_i<\delta_i$. Its smallest maximum capacity is
\begin{equation}\label{eq:orig21}
C_i^N=\kappa_i^{\max}\bar G_i^{-1}\!\left(\frac{\delta_i-\gamma_i\sigma_i}{\chi_i-\gamma_i}\right)-h_i.
\end{equation}
It increases strictly with $\gamma_i$ and diverges as $\gamma_i\uparrow\delta_i/\sigma_i$. In particular, the regular regime $\gamma_i<\delta_i$ ensures a finite neutralising line.
\end{proposition}

\subsection{What changes when ordinary reserves may be replaced?}\label{sec:III.D}
For a weaker positive floor $r_i\in(0,h_i]$, replace $h_i$ in \hyperref[eq:orig17]{(17)} by $r_i$. The same construction and implementation equivalence apply, with canonical desired reserves $\max\{r_i,H_i^{\mathrm{const}}(\Delta;K_i)\}$. At $r_i=0$ the floor is automatic: a constant line $K_i$ maximises repayment among all entitlements bounded by $K_i$. Capping that constant line at the amount which already makes desired reserves zero is response-equivalent, although it is no longer an upper envelope of all admissible entitlements.

Lowering the floor expands the policy class and weakly lowers the implementation-budget infimum. It can also allow positive entitlement at $\Delta_i=0$ and lower the normal-state reserve target. Section~\ref{sec:V} shows that the reserve mandate can raise the capacity infimum even when the relaxed policy keeps entitlement zero at full payment.

\section{When flexible contracts save committed capacity}\label{sec:IV}
Assume full-payment feasibility and $\rho(M_0)<1$. Put
\begin{equation}\label{eq:orig22}
d_i=\frac{e_i+\bar z_i-\bar p_i-h_i}{\bar p_i}\geq0,\qquad x=\mathbf 1-s,\qquad v=D_{\bar p}^{-1}K.
\end{equation}
At zero usage prices, $\ell_i^N(\Delta)=\nu_i\Delta$, so
\begin{align}\label{eq:orig23}
H_i^{\mathrm{can}}(\Delta;K_i)&=h_i+[\nu_i\Delta-K_i]^+,\\\label{eq:orig24}
x=T_{v,d}(x)&:=\operatorname{clip}_{[0,1]}\bigl(\max\{M_0x-d,Mx-d-v\}\bigr).
\end{align}

% Transcription of source PDF pages 12--14; starts in the middle of section 4.
The first branch protects baseline desired reserves. The second applies when committed capacity is exhausted. Full payment corresponds to zero deficit.

At fixed $L,e,h,k$, greater confidence sensitivity weakly raises the zero-price budget infimum (\hyperlink{th:corollary15}{Corollary 15} in Appendix~\ref{app:A}). Changes in funding costs generally change $h$ too.

\subsection{The critical affine benchmark}\label{sec:IV.A}
Affine attenuation offsets a constant fraction $\alpha_i$ of additional desired reserves. At zero prices it is the linear entitlement $\ell_i^\alpha(\Delta)=\alpha_i\nu_i\Delta$; the canonical contract can instead exhaust the same cap at an intermediate shortfall. Optimising both allocations isolates the value of contract shape. At positive prices, ``affine'' describes desired reserves; the implementing entitlement is generally nonlinear (Appendix~\ref{app:B}).

Write
\begin{equation}\label{eq:orig25}
\tau=M_0\mathbf1,\qquad \bar v_i=\nu_i\tau_i,\qquad A(v)=\operatorname{diag}(1+\nu_i-v_i/\tau_i)M_0.
\end{equation}
Assume $M_0$ is irreducible and $n\ge2$, so $\tau_i>0$. The relevant normalised-capacity box is $0\le v\le\bar v$, with $v_i=0$ at banks with $\nu_i=0$. At these caps, the linear-attenuation contract in Appendix~\ref{app:B} induces the deficit map
\begin{equation}\label{eq:orig26}
T^{\mathrm{aff}}_{v,d}(x)=\operatorname{clip}_{[0,1]}(A(v)x-d).
\end{equation}
Here $v_i=\alpha_i\nu_i\tau_i$. At $d=0$, the affine contract makes full payment unique exactly when $\rho(A(v))<1$. This is also the exact condition for unique full payment uniformly over $d\ge0$.

\begin{theorem}[Contract shape at the affine implementation boundary]\hypertarget{th:theorem8}{}
At zero usage prices, suppose $M_0$ is irreducible, $\rho(M_0)<1$, $0\le v\le\bar v$, and $\rho(A(v))=1$. Let $r>0$ satisfy $A(v)r=r$, normalised by $\max_i r_i=1$, and put
\begin{equation}\label{eq:orig27}
\theta_i=\frac{(M_0r)_i}{\tau_i}\in(0,1].
\end{equation}
Canonical contracts implement full payment uniquely at $d=0$ if and only if
\begin{equation}\label{eq:orig28}
\text{there exists }i\text{ with }0<v_i<\bar v_i\text{ and }\theta_i<1.
\end{equation}
If the condition fails, $r$ itself is a nonzero deficit equilibrium under the canonical contract. If it holds, canonical contracts implement full payment uniquely for every $d\ge0$, while the affine contract at those capacities does not implement uniquely at $d=0$.
\end{theorem}

The normalised Perron vector describes the largest scaling of the critical affine freeze mode that fits in the unit deficit box. The fraction $\theta_i$ is the share of bank $i$'s contractual incoming payments missing in that configuration. At $\theta_i<1$, the affine schedule makes only the share $\theta_i$ of the bank's cap available. For a partially supported bank, the canonical schedule makes more credit available at that intermediate shortfall using the same cap. This additional entitlement rules out the critical freeze under condition \hyperref[eq:orig28]{(28)}.

A positive left Perron vector forces every nonzero canonical fixed deficit onto the affine Perron ray. The test is exact at the critical allocation.

\subsection{A saving against the optimally allocated affine class}\label{sec:IV.B}
A standing facility fixes its terms across settlement dates with unchanged obligations and funding primitives. At settlement, the realised cash position $e$ is common knowledge. The guarantee covers every position in which full payment preserves baseline reserves.

Let $w_i=k_i\bar p_i>0$, so $w^\top v$ is the reservation budget. Consider uniform implementation over $d\ge0$, allowing signed net resources as in Section~\ref{sec:II}. Larger $d$ reduces both deficit maps and preserves zero, so $d=0$ is the worst case. Define
\begin{align}\label{eq:orig29}
\mathcal{V}_{\mathrm{aff}}&=\inf\{w^\top v:0\le v\le\bar v,\ \rho(A(v))<1\},\\\label{eq:orig30}
\mathcal{V}_{\mathrm{can}}&=\inf\{w^\top v:0\le v\le\bar v,\ T_{v,0}\text{ has only fixed point }\mathbf 0\}.
\end{align}
\begin{theorem}[Strict general-network commitment savings]\hypertarget{th:theorem9}{}
At zero usage prices, suppose $M_0$ is irreducible, $\rho(M_0)<1<\rho(M)$ and $w>0$. Then
\begin{equation}\label{eq:orig31}
\mathcal{V}_{\mathrm{aff}}=\min\{w^\top v:0\le v\le\bar v,\ \rho(A(v))\le1\},
\end{equation}
and every minimiser has spectral radius one. If at least one minimiser satisfies \hyperref[eq:orig28]{(28)}, then
\begin{equation}\label{eq:orig32}
\mathcal{V}_{\mathrm{can}}<\mathcal{V}_{\mathrm{aff}}.
\end{equation}
Under the same optimiser condition, a strict budget difference persists when every full-payment reserve surplus is sufficiently small and positive: there exist $\epsilon>0$ and budgets $B<B'$ such that one canonical allocation of cost $B$ implements uniquely for all $d\ge0$, whereas no affine allocation costing at most $B'$ does so for any $d\in[0,\epsilon]^n$.
\end{theorem}

The comparison optimises within the entire affine class. The implemented debtor-side payoffs coincide because all entitlements vanish at full payment (\hyperlink{th:proposition5}{Proposition 5}). The saving accrues to the provider's reservation budget.

\begin{corollary}[Generic strict savings in dense networks]\hypertarget{th:corollary10}{}
Fix $n\ge3$ and $w>0$. Consider the parameter regime
\begin{equation}\label{eq:orig33}
(M_0)_{ii}=0,\quad (M_0)_{ij}>0\ (i\ne j),\quad \tau_i=(M_0\mathbf1)_i<1,\quad \nu_i>0,\quad \rho(M)>1.
\end{equation}
There is an exceptional set $E_w$, relatively closed, nowhere dense and null in the independent off-diagonal and confidence coordinates, such that outside $E_w$ every minimiser of the closed affine problem \hyperref[eq:orig31]{(31)} satisfies \hyperref[eq:orig28]{(28)}. Hence $\mathcal{V}_{\mathrm{can}}<\mathcal{V}_{\mathrm{aff}}$ on an open dense, full-measure subset of \hyperref[eq:orig33]{(33)}, for every fixed $w$.
\end{corollary}

In the dense-network regime \hyperref[eq:orig33]{(33)}, strict savings hold generically even when some banks have amplified row sums below one. The threshold $\rho(M)>1$ concerns system-wide feedback.

Every directed cycle with at least three banks also admits an open family of heterogeneous parameters with strict savings on the given cycle support (\hyperlink{th:corollary16}{Corollary 16} in Appendix~\ref{app:A}).

\subsection{Exact global budgets in an identical three-bank cycle}\label{sec:IV.C}
Consider three active banks, each owing $1/2$ to the preceding bank in the cycle and $1/2$ to a pure creditor, with total nominal obligation one. Use unit reservation weights, zero usage prices and $\nu_i=3$ for all three. Thus
\begin{equation}\label{eq:orig34}
M_0=\frac12\begin{pmatrix}0&1&0\\0&0&1\\1&0&0\end{pmatrix},\qquad
M=\begin{pmatrix}0&2&0\\0&0&2\\2&0&0\end{pmatrix},\qquad \bar v_i=\frac32.
\end{equation}
The banks can have identical funding laws and baseline reserves; for instance exponential shocks, $\chi_i=1$, $\delta_i=\exp(-1)$, $\omega_i=1$ and $\psi_i=3$ give $h_i=1$. At $d=0$, net resources are $e_i=3/2$.

\begin{proposition}[A twenty-percent reduction in the global capacity infimum]\hypertarget{th:proposition11}{}
For the cycle \hyperref[eq:orig34]{(34)}, the uniform implementation-budget infima are
\begin{equation}\label{eq:orig35}
\mathcal{V}_{\mathrm{can}}=2,\qquad \mathcal{V}_{\mathrm{aff}}=\frac52.
\end{equation}
Canonical caps $(3/2,0,1/2+\eta)$ implement uniquely for every $d\ge0$ whenever $0<\eta<1$. Every canonical allocation with total cap at most 2 leaves a lower equilibrium at $d=0$.
\end{proposition}

% Transcribed from source PDF pages 15--17. Starts inside Section 4.3.
Neutralising bank~1's reserve response reduces its deficit transmission to $1/2$, so a partial cap at bank~3 can eliminate the freeze. At $d=0$, equal caps of at most one sustain the all-one deficit. The least-cost affine boundary vector $v=(3/2,0,1)$ has Perron vector $r=(1/2,1,1/2)$ and a partially supported bank~3 with $\theta_3=1/2$, so \hyperlink{th:theorem8}{Theorem~8} applies.

An equality case illustrates the role of $\theta_i$. In the two-bank network
\begin{equation}\label{eq:orig36}
M_0=\begin{pmatrix}0&4/5\\1/5&0\end{pmatrix},\qquad \nu_1=\nu_2=2,
\end{equation}
unit weights give $V_{\rm can}=V_{\rm aff}=11/60$. At the critical affine allocation $(0,11/60)$, $r=(1,5/12)$ and the only partially supported bank has $\theta_2=1$. Its counterparty pays nothing in the normalised mode, so linear attenuation already makes that bank's full cap available (Appendix~\ref{app:A.11}).

\subsection{Persistence at positive usage prices}\label{sec:IV.D}
At a positive price the benchmark remains affine attenuation of desired reserves, $h_i+(1-\alpha_i)\nu_i\Delta_i$, implemented by the priced inverse entitlement in Appendix~\ref{app:B}. Let $V_{\rm aff}(\gamma)$ and $V_{\rm can}(\gamma)$ be the corresponding uniform budget infima, keeping all other funding and reservation-cost primitives fixed.

\begin{corollary}[An explicit positive-price capacity guarantee]\hypertarget{th:corollary12}{}
Let $\widehat K$ implement uniformly at zero usage prices, with $\widehat K_i\leq \nu_i\bar z_i$ and cost $B$. Suppose $B<\underline B\leq \mathcal V_{\rm aff}(0)$. For the supported banks $\mathcal P=\{i:\widehat K_i>0\}$, choose $\varepsilon_i>0$ with $\sum_{i\in\mathcal P} k_i\varepsilon_i<\underline B-B$, setting the other allowances to zero. Using the survival value $\sigma_i$ from \hyperlink{th:proposition7}{Proposition~7}, put, for $i\in\mathcal P$,
\begin{equation}\label{eq:orig37}
\begin{aligned}
\kappa_i^{\max}&=\omega_i+\psi_i\bar z_i, &\sigma_i&=\bar G_i(h_i/\kappa_i^{\max}),\\
t_i&=\bar G_i(c_i+\varepsilon_i/\kappa_i^{\max}), &\Gamma_i&=\min\left\{\frac{\delta_i}{2},\frac{\delta_i-\chi_i t_i}{\sigma_i-t_i}\right\}>0.
\end{aligned}
\end{equation}
For $0\leq\gamma_i\leq\Gamma_i$ on $\mathcal P$ and $0\leq\gamma_i<\delta_i$ elsewhere, canonical capacity bounds $\widehat K+\varepsilon$ implement uniformly and satisfy
\begin{equation}\label{eq:orig38}
\mathcal V_{\rm can}(\gamma)\leq B+\sum_{i\in\mathcal P}k_i\varepsilon_i<\underline B\leq \mathcal V_{\rm aff}(\gamma).
\end{equation}
\end{corollary}

With a strict zero-price gap, equation~\hyperref[eq:orig37]{(37)} uses survival values to give an explicit range of positive usage prices that preserves the gap. If $\underline B$ bounds state-specific affine costs over a surplus neighbourhood, the same price box applies throughout that neighbourhood.

For the exponential three-bank cycle, take $\widehat K=(1.5,0,0.6)$, $B=2.1$, $\underline B=2.5$ and $\varepsilon_1=\varepsilon_3=0.15$. Both supported banks have $\kappa_i^{\max}=2.5$, $c_i=h_i=\chi_i=1$ and $\delta_i=e^{-1}$. Hence
\begin{equation}\label{eq:orig39}
\Gamma_i=\frac{e^{-1}-e^{-1.06}}{e^{-0.4}-e^{-1.06}}\simeq0.066150036.
\end{equation}
For every price vector $0\leq\gamma_i\leq0.06615$, canonical caps $(1.65,0,0.75)$ give unique full payment uniformly at cost $2.4<2.5\leq V_{\rm aff}(\gamma)$.

\section{Eligibility costs and the allocation of support}\label{sec:V}
\subsection{Zero-price eligibility costs in cycles}\label{sec:V.A}
Throughout this subsection, usage prices are zero, $\gamma_i=0$ for every active bank. Nominal obligations and per-unit reservation costs are normalised to one. For a directed cycle with $n\geq2$, let
\[
(M_0)_{1n}=\beta_1,\qquad (M_0)_{i,i-1}=\beta_i\quad(i\geq2),\qquad 0<\beta_i<1.
\]
Remaining obligations go to pure creditors. Write $m_i=(1+\nu_i)\beta_i$ and take $m_i<1$ for $i\geq2$, allowing positive confidence sensitivity at every bank. Let $d\geq0$ and define the unassisted endpoint path
\begin{equation}\label{eq:orig40}
\widetilde y_1=1,\qquad \widetilde y_i=m_i\widetilde y_{i-1}-d_i\quad(i\geq2),\qquad A_m=m_1\widetilde y_n-1-d_1>0.
\end{equation}
The last inequality ensures a baseline freeze and gives $\widetilde y_i>0$ and $m_1>1$, making bank~1 the cycle's amplifying hub. The other banks attenuate deficits along the path to the hub. This structure isolates how support changes the deficit reaching bank~1 and where commitment capacity is most effective.

At $x_1=1$, the programme fixes $q_1=1$ and uses $q_i$ as upper bounds on the other banks' recursive endpoint deficits. Each bound can accommodate both reserve-response branches simultaneously.

\begin{theorem}[Exact cycle programme and the cost of reserve preservation]\hypertarget{th:theorem13}{}
At zero usage prices the reserve-preserving capacity infimum is the value of the compact linear programme
\begin{equation}\label{eq:orig41}
\begin{aligned}
\mathcal C_h=\min_{K,q}\quad &\sum_{i=1}^{n}K_i\\
\text{subject to}\quad &0\leq K_i\leq m_i-\beta_i,\quad q_1=1,\quad0\leq q_i\leq1,\\
&q_i\geq\beta_i q_{i-1}-d_i,\quad q_i\geq m_i q_{i-1}-d_i-K_i\quad(i\geq2),\\
&m_1q_n-d_1-K_1\leq1.
\end{aligned}
\end{equation}
The programme covers both reserve-response branches under \hyperref[eq:orig40]{(40)}. If $h_n>A_m/m_1$, the relaxed class with $\ell_i(0)=0$ has exact infimum $C_0=A_m/m_1$, approached by support only at bank~$n$. The sharp comparison is
\begin{align}\label{eq:orig42}
\mathcal C_h>\mathcal C_0&\iff m_1(\beta_n\widetilde y_{n-1}-d_n)>1+d_1,\\\label{eq:orig43}
\mathcal C_h=\mathcal C_0&\iff \mathcal C_0\leq \nu_n\beta_n\widetilde y_{n-1}.
\end{align}
\end{theorem}

Under relaxed eligibility, bank $n$ is the most effective recipient. Its payment goes directly to the amplifying bank. Under the theorem's reserve condition, preserving ordinary self-insurance raises the capacity cost exactly when bank $n$'s required support exceeds its incremental-risk entitlement at the critical freeze. In that case, unique implementation also requires support at another bank.

For the targeting bound, set $G_1=1$, $G_n=m_1$ and $G_i=m_1\prod_{j=i+1}^{n}m_j$ for $2\leq i<n$. Put $\vartheta=m_1-\max_{j\ne n}G_j>0$. Every relaxed schedule that implements with total capacity $C$ satisfies
\begin{equation}\label{eq:orig44}
\sum_{j\ne n}K_j<\frac{m_1}{\vartheta}(C-C_0).
\end{equation}
As $C$ approaches $C_0$, support concentrates on bank~$n$.

\subsubsection*{Eligibility costs with positive reserve surpluses.}

Take
\[
\beta=(3/4,2/5,4/5),\quad m=(2,4/5,9/10),\quad \nu=(5/3,1,1/8),\quad d_i=0.01,\quad h_i=1.
\]
The fully neutralised path is $(1,0.39,0.302)$, with root excess $2(0.302)-1.01=-0.406$. The unassisted path is $\widetilde y=(1,0.79,0.701)$ and satisfies the strict-cost test. The reserve-preserving budget infimum and its boundary allocation are
\begin{equation}\label{eq:orig45}
C_h=\frac{337}{1600}=0.210625,\qquad K^h=(0,0.14625,0.064375),\qquad C_0=0.196.
\end{equation}
Under relaxed eligibility, capacity at the threshold is concentrated at bank~3. Preserving ordinary self-insurance raises the budget threshold by 7.46\% and puts about 69\% of it at bank~2. The endpoint is $(1,0.64375,0.505)$. A small increase in the root cap gives unique implementation. Exponential shocks with $\chi_i=1$, $\delta_i=e^{-1}$, $\omega_i=1$ and $\psi_i=\nu_i$ generate these primitives with $e=(1.26,1.61,1.21)$.

% Reconstructed from manuscript PDF pp. 18--24. Page 24 ends mid-proof.
\subsection{Exact positive-price infima in the amplified pair}\label{sec:V.B}
Take two banks with unit nominal obligations and unit per-unit reservation costs,
$d_1,d_2\geq 0$, $(M_0)_{12}=a$ and $(M_0)_{21}=b$. Assume $a,b\in(0,1)$,
$\nu_1=\nu>0$ and $\nu_2=0$. Put $m=(1+\nu)a$, $b_d=b-d_2$ and
$A=mb_d-1-d_1>0$. For bank 1 suppose $Y$ is standard exponential,
$c=\log(\chi/\delta)$, $h=\omega c$, $\nu=\psi c$, and the usage price is
$0\leq\gamma<\delta<\chi$. Define

\begin{equation}\label{eq:orig46}
\begin{gathered}
\kappa_*=\omega+\psi ab_d,\quad R_*=h+1+d_1-ab_d,\quad \alpha_*=A/(\nu ab_d),\\
\kappa_{\max}=\omega+\psi a,\quad T_*=h+(1-\alpha_*)\nu a,\quad
\mathcal L_\gamma(\kappa,T)=\kappa\log\frac{\chi-\gamma}{\delta-\gamma e^{-T/\kappa}}-T.
\end{gathered}
\end{equation}
\begin{corollary}[Exact priced contract-class comparison]\hypertarget{th:corollary14}{}
For the pair above, the exact capacity infima are
\begin{equation}\label{eq:orig47}
K_{\mathrm{can}}(\gamma)=\mathcal L_\gamma(\kappa_*,R_*),\qquad
K_{\mathrm{aff}}(\gamma)=\mathcal L_\gamma(\kappa_{\max},T_*).
\end{equation}
The first optimises over all continuous reserve-preserving incoming-shortfall schedules,
and the second over the affine reserve-target class. For every regular price,
\[
K_{\mathrm{can}}(\gamma)<K_{\mathrm{aff}}(\gamma),\qquad 0\leq\gamma<\delta.
\]
Unique implementation requires capacity strictly above the corresponding threshold.
Setting $d_1=d_2=0$ gives the exact standing uniform-resource infima.
\end{corollary}

At zero usage prices, the values reduce to $A$ and $A/b_d$.

\subsection{Sterling settlement benchmarks}\label{sec:V.C}
The timing is motivated by payment systems in which banks can hold outgoing payments until incoming payments settle
(\href{https://www.bankofengland.co.uk/-/media/boe/files/payments/liquidity-saving-mechanism-user-guide.pdf}{Bank of England, 2021, \textit{CHAPS Liquidity Saving Mechanism User Guide}, Section~1}).
The two benchmark cases specify obligations for a wholesale settlement window.
Banks choose early payments in the morning and can draw credit to meet a
midday funding need. Deferred principal is due at the afternoon cut-off.
Reservation costs per pound are the same across banks.

\vspace{5bp}
\subsubsection*{A standing facility for a three-bank payment cycle.}
A sterling settlement bank (A), a dealer bank (B) and a commercial bank (C)
have linked payment obligations. A owes B \pounds82.5m, B owes C \pounds80m,
and C owes A \pounds96m. The rest of each bank's obligations go to creditors
that make no payments in this window.

\vspace{5bp}
{\small
\noindent\begin{tabular*}{\linewidth}{@{\extracolsep{\fill}}lrrrrr@{}}
\toprule
Bank & Gross due & Other outflows & Opening cash & Baseline reserve & $\psi_i$ \\
\midrule
A & 120 & 37.5 & 38 & 14 & 0.875 \\
B & 110 & 30 & 37.5 & 10 & 0.20 \\
C & 100 & 4 & 28 & 8 & 0.20 \\
\bottomrule
\end{tabular*}\par
}
\noindent{\small Monetary quantities are in millions of pounds. Opening cash is unrestricted.}

Banks face unit-exponential shocks with $\omega_i=h_i$ and $\delta_i=\chi_i e^{-1}$,
so $c_i=1$ and $\nu_i=\psi_i$. Each \pounds1 shortfall in incoming payments raises A's mean
interim funding need by 87.5p, compared with 20p at B and C. At the opening
cash positions shown, full payment leaves each bank exactly its baseline reserve.
Without the facility, early payments of \pounds0m, \pounds11m and \pounds13.6m
also form an equilibrium. The standing facility must work at these opening
balances and at any resource position with $d\geq0$.

At zero usage prices, the standing capacity thresholds are \textbf{\pounds20.67m
under the canonical schedule and \pounds23.33m under optimised affine attenuation},
an 11.4\% saving. Both boundary allocations commit about \pounds7.33m to B.
The entire \pounds2.67m saving is at C. Its critical shortfall is five-sixths
of \pounds80m, or about \pounds66.67m. At $\nu_C=0.20$, the canonical cap at C
is about \pounds13.33m. Affine attenuation needs a \pounds16m cap to supply
that much there. Canonical caps of \pounds7.5m at B and \pounds13.5m at C
give unique full payment for all $d\geq0$, with \pounds21m of capacity.

\vspace{5bp}
\paragraph{Calculation.}
Index A, B and C by 1, 2 and 3, respectively. The cycle coefficients are
$\beta=(0.8,0.75,0.8)$ and $m=(1.5,0.9,0.96)$.
At $d=0$, the affine boundary has $\prod_i(m_i-v_i)=1$.
In log coefficients, maximising $\sum_i\bar p_i(m_i-v_i)$ is a convex
maximisation over a box cut by a plane, so a vertex suffices.
The five vertex budgets, in \pounds m, are $70/3$, $425/18$, $88/3$,
$179/6$ and $370/9$.
For canonical caps, apply the endpoint test in
Appendix~\ref{app:A.14} with cost $\sum_i\bar p_i v_i$.
At the boundary, $q_3\geq 0.8q_2$ and $q_3\leq(1+v_1)/1.5$.
The constraints $v_2\geq 0.9-q_2$ and $v_3\geq 0.96q_2-q_3$ give
\[
  \sum_i \bar p_i v_i\ \geq\ 120v_1+99-14q_2-100q_3
  \ \geq\ \frac{62}{3}+\frac{125}{3}v_1 .
\]
Equality occurs at $(v_1,q_2,q_3)=(0,5/6,2/3)$. Increasing B's cap makes the
root test strict. The \pounds21m caps give an endpoint of $549/550<1$.

\subsubsection*{A priced facility for two settlement banks.}
With a \pounds17m cap and a usage charge of 0.4 basis points, the canonical
schedule makes full payment unique. The best affine schedule at the same
cap still admits a freeze in which A pays nothing and B pays \pounds14.7m.

A owes B \pounds78m and B owes A \pounds75m. They owe \pounds22m and
\pounds15m, respectively, to pure creditors. Each \pounds1 incoming-payment
shortfall raises A's expected interim need by 75p. B's diversified funding
makes its interim funding scale independent of A's payment.

\vspace{5bp}
{\small
\noindent\begin{tabular*}{\linewidth}{@{\extracolsep{\fill}}lrrrr@{}}
\toprule
Bank & Gross due & Opening cash & Mean need at full payment & Reserve surplus \\
\midrule
A & 100 & 43.479 & 15 & 2.0 \\
B & 90 & 27.883 & 12 & 2.7 \\
\bottomrule
\end{tabular*}\par
}
\noindent{\small Amounts are in millions of pounds. Opening cash is rounded and
excludes the late-interest pledge. Reserve surplus is measured after full early payment.}

Funding shocks are unit exponential with $\omega=(15,12)$ million and
$\psi=(0.75,0)$. Emergency funding costs 2.4 bp per uncovered pound. Deferral
costs 0.8 bp per pound, including a 0.2 bp late charge backed by separate
pledges of \pounds2,000 and \pounds1,800. The facility charges 0.4 bp per
pound drawn. All prices are one-off charges over the settlement window.

Index A and B by 1 and 2, respectively. Scaling each bank's payments by its own
gross obligations gives $a=0.75$, $b=78/90$, $d_1=0.02$ and $d_2=0.03$.
Here $c=\log 3$ and $\nu_2=0$, so B needs no capacity. The scaled system
satisfies the endpoint condition of \hyperlink{th:corollary14}{Corollary~14}.
Bank A faces a \pounds62.75m incoming-payment shortfall at the affine freeze.
In millions of pounds,
$(\kappa^*,R^*)=(62.0625,55.7292)$ and
$(\kappa^{\max},T^*)=(71.25,63.3915)$ to the displayed precision.
Equation~\hyperref[eq:orig47]{(47)} gives capacity infima of
\textbf{\pounds15.27m for the canonical contract and \pounds18.27m for
optimised affine attenuation}, a 16.4\% reduction.

At a \pounds17m cap, the root deficit at this endpoint before clipping is
0.9863 for the canonical schedule and 1.0085 for the affine schedule. At full
payment the facility remains undrawn.

\begin{figure}[!tb]
  \centering
  \includegraphics[width=0.96\linewidth]{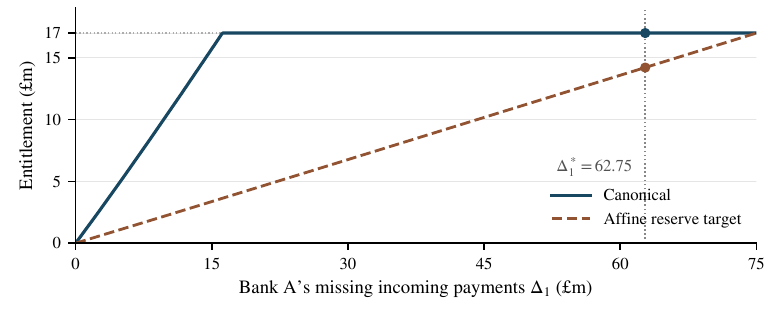}
  \caption{Bank A's entitlements at a \pounds17m cap and 0.4 bp usage charge.
At the \pounds62.75m shortfall in the affine freeze, the canonical schedule offers
\pounds17m and breaks the freeze. Affine attenuation offers \pounds14.21m,
leaving \pounds2.79m of the cap unavailable.}
  \label{fig:settlement}
\end{figure}
\FloatBarrier

\section{Conclusion}\label{sec:VI}

{
\noindent Limited liquidity commitments can coordinate early repayment by
insuring additional funding risk while preserving ordinary self-insurance.
At a given capacity vector, the canonical contract implements unique full
payment whenever any admissible continuous schedule can, including when
alternatives induce nonmonotone repayment responses. This reduces functional
contract design to capacity allocation.

Strict savings over optimised affine reserve attenuation are generic in the
stated dense-network regime and arise in open families of directed cycles.
A sharp spectral test identifies when the canonical contract eliminates the
critical affine freeze. Passing the test at a least-cost affine boundary
allocation guarantees a strict saving. In cycles with one amplifying hub,
the exact programme identifies when incremental-risk eligibility raises
capacity costs and requires support beyond the most effective recipient
under relaxed eligibility. General-network price bounds and exact two-bank
infima establish savings at positive usage prices. The facility saves capacity
by making support available at the shortfall that sustains the freeze while
preserving ordinary self-insurance.
\par
}

\section*{Statements and Declarations}
\paragraph{Funding.}
This research received no specific grant from any funding agency in the public, commercial or not-for-profit sectors.

\paragraph{Competing interests.}
The author declares no competing interests.

\paragraph{Data availability.}
No external empirical dataset was analysed. All parameters needed to reproduce the analytical illustrations are specified in the article.

\begingroup
\fontsize{9}{10}\selectfont
\setlength{\bibsep}{0pt}
\setlength{\bibhang}{10pt}

\endgroup

\clearpage
\appendix
\WorkingPaperAppendixHeadings
\section{Proofs}\label{app:A}
\subsection{Optimal repayment}\label{app:A.1}
\begin{proof}[Proof of \hyperlink{th:proposition2}{Proposition 2}\nopunct]
Fix $s_{-i}$ and suppress the index. Feasible payments range over $p\in[0,\min\{\bar p,a\}]$ and $R=a-p\geq0$. Up to the own-action-independent constant $-\chi\kappa\mathbb E[Y]$, payoff can be written
\[
V(R;\kappa)-\delta(\bar p-p),\qquad V(R;\kappa)=\chi\int_0^R\bar G(x/\kappa)\,dx.
\]
The first two payment derivatives are $\delta-\chi\bar G(R/\kappa)$ and $\chi\bar G'(R/\kappa)/\kappa<0$. The optimum is immediate on a singleton interval and otherwise unique by strict concavity. For $\delta<\chi$ the unconstrained target is $H=\kappa\bar G^{-1}(\delta/\chi)$, and the constrained optimal payment is $\min\{\bar p,[a-H]^+\}$. If $\delta\geq\chi$, the derivative is nonnegative throughout, and strictly positive away from a possible endpoint, so maximal feasible payment is optimal. Then $H=0$ yields the same expression.

Because $H\geq0$, $[[e+z]^+-H]^+=[e+z-H]^+$, proving \hyperref[eq:orig9]{(9)} even for negative net resources. The comparison $B\leq\Phi$ follows directly. For $a>0$, maximal feasible payment is strictly suboptimal exactly when its left marginal derivative is negative, or $\chi\bar G([a-\bar p]^+/\kappa)>\delta$. Finally differentiation of the affine expression in an interior regime gives \hyperref[eq:orig11]{(11)}.
\end{proof}

\subsection{Standard network properties}\label{app:A.2}
\begin{proof}[Proof of \hyperlink{th:lemma3}{Lemma 3}\nopunct]
The affine map $g+Ms$ has a nonnegative interaction matrix $M$. Clipping it gives a continuous, isotone map on $[0,1]^n$. Tarski's theorem (\hyperlink{bib:tarski1955}{Tarski 1955}) gives a nonempty complete lattice of fixed points. Iterates from zero increase and are bounded by every fixed point. Iterates from one decrease and dominate every fixed point. Their limits are fixed by continuity and equal the least and greatest equilibria. Pointwise increases of the map increase both extremal limits. Higher $e$ raises the map, and higher $h$ or $\nu$ lowers it since $\Delta\geq0$.

For any $s,t$, one-Lipschitz clipping gives $|B(s)-B(t)|\leq M|s-t|$. If $\rho(M)<1$, let $\xi=(I-M)^{-1}\mathbf1\geq\mathbf1$. Then $M\xi=\xi-\mathbf1\leq\beta\xi$, with $\beta=1-1/\|\xi\|_\infty<1$. Thus the map is a contraction in $\|x\|_\xi=\max_i|x_i|/\xi_i$; uniqueness and geometric convergence follow. Frobenius block form gives $\rho(M)=\max_C\rho(M_{CC})$. If every strongly connected component had radius below one, the whole map would be a contraction in such a norm; contraposition proves the necessary condition for multiplicity.
\end{proof}

\subsection{Full payment and a freeze}\label{app:A.3}
\begin{proof}[Proof of \hyperlink{th:lemma4}{Lemma 4}\nopunct]
Substituting $s=\mathbf1$ into \hyperref[eq:orig9]{(9)} gives $B_i(\mathbf1)=1$ exactly when $e_i+\bar z_i\geq\bar p_i+h_i$. Substituting $s=\mathbf0$ gives $B_i(\mathbf0)=0$ exactly when $e_i\leq h_i+\nu_i\bar z_i$. Their intersection is \hyperref[eq:orig13]{(13)}. The mechanical map has interaction matrix $M_0$ and is a contraction in a weighted norm when $\rho(M_0)<1$. Full-payment feasibility implies that $\mathbf1$ is its fixed point, hence its unique one.
\end{proof}

\subsection{Debtor-side coordination payoffs}\label{app:A.4}
\begin{proof}[Proof of \hyperlink{th:proposition5}{Proposition 5}.\nopunct]
At a fixed feasible own payment, higher counterparty payments weakly increase cash and reduce $\kappa_i$. Under the same shock $Y_i$, the shortage cost weakly falls in each state. The total cost per unit deferred, including late interest paid, is fixed. The feasible interval expands, so the maximised net payoff is nondecreasing in counterparty payments. This gives the ranking at ordered equilibria.

If $z_i(s_{-i})<\bar z_i$, full-payment feasibility gives $e_i+\bar z_i\geq\bar p_i+h_i>0$. Switching counterparties to full payment strictly increases cash and reserves at the original own action. Positive funding survival at every finite reserve implies a strict reduction in expected shortage costs, even at the smaller full-payment scale. Optimising preserves the gain. At full payment the facility has zero entitlement and the same funding and deferral costs as the baseline.
\end{proof}

\subsection{Canonical contracts and reduction to capacities}\label{app:A.5}
\begin{proof}[Proof of \hyperlink{th:theorem6}{Theorem 6}\nopunct]
Suppress the bank index and put $c=\bar G^{-1}(\delta/\chi)>0$. For every $\Delta$, $h/\kappa\leq c$ and
\[
0<\frac{\delta-\gamma\bar G(h/\kappa)}{\chi-\gamma}\leq\frac{\delta}{\chi}<1.
\]
The first inequality follows from $\gamma<\delta$; the second uses $\bar G(h/\kappa)\geq\bar G(c)=\delta/\chi$. Formula \hyperref[eq:orig17]{(17)} is finite and nonnegative. It solves $F(h;\kappa,\ell^N)=\delta$. At $\Delta=0$, $h/\kappa=c$, so $\ell^N(0)=0$. As $\Delta$ rises, $\kappa$ rises and $h/\kappa$ falls. The inverse-survival argument weakly falls and its inverse weakly rises. Thus $\ell^N$ is nondecreasing and continuous; it is zero identically if $\psi=0$. Joint continuity of $H^{\mathrm{const}}(\Delta;\ell)$ follows from continuity and strict decrease of $F$ in $R$, including its zero-target boundary; the bound $0\leq H^{\mathrm{const}}\leq\kappa c$ rules out escaping roots.

Because $h>0$, strict monotonicity of $F$ in both reserve and entitlement gives
\[
H^{\mathrm{const}}(\Delta;\ell)\geq h\Longleftrightarrow F(h;\kappa,\ell)\geq\delta\Longleftrightarrow\ell\leq\ell^N(\Delta).
\]
Every admissible entitlement therefore lies below $\min\{K,\ell^N\}$, and that schedule is itself continuous and admissible. When $K<\ell^N(\Delta)$ it gives the constant-line target $H^{\mathrm{const}}(\Delta;K)>h$; otherwise it gives $h$. This proves \hyperref[eq:orig18]{(18)}. Desired reserves under a constant line are nondecreasing in $\kappa$, since $F$ is nondecreasing in $\kappa$ at fixed $R,\ell$ and strictly decreasing in $R$. Therefore $H^{\mathrm{can}}(\Delta;K)$ is nondecreasing in $\Delta$. Higher counterparty payments increase cash and lower $\Delta$, making $B^K$ continuous and isotone. A larger entitlement weakly lowers desired reserves, proving pointwise repayment dominance.

Under full-payment feasibility, every admissible schedule has $\ell_i(0)=0$ and $H_i^\ell(0)=h_i$, so $\mathbf1$ is an equilibrium. Suppose some admissible continuous schedule uniquely implements it, but $B^K$ has a fixed point $s\ne\mathbf1$. For every $y\in[\mathbf0,s]$, pointwise dominance and isotonicity of $B^K$ give
\[
\mathbf0\leq B^\ell(y)\leq B^K(y)\leq B^K(s)=s.
\]
The continuous map $B^\ell$ sends the compact convex order interval $[\mathbf0,s]$ into itself. Brouwer's theorem (\hyperlink{bib:brouwer1911}{Brouwer 1911}) gives a fixed point there, different from $\mathbf1$, a contradiction. Conversely the canonical schedule is admissible. Standard iteration for its isotone map gives the stated convergence criterion.

At $K=C^N$, canonical reserves are $h$ for every profile. Its interaction matrix is $M_0$, so regularity and full-payment feasibility imply uniqueness. Larger caps give the identical entitlement. For any admissible schedule let $\widehat K_i=\max_\Delta\ell_i(\Delta)$. The envelope gives $\widehat K_i\leq C_i^N$. Replacing it with the canonical schedule at $\widehat K$ preserves the actual maximum commitment and the possibility of unique implementation. Conversely every canonical schedule with $K\leq C^N$ has actual maximum capacity $K$. Hence the two infima agree. Zero entitlement at full payment implies zero lending for every interim shock, completing the proof.
\end{proof}
\subsection{Confidence sensitivity and required commitment}\label{app:A.6}
\begin{corollary}[Confidence sensitivity and required commitment]\hypertarget{th:corollary15}{}
Consider zero usage prices and canonical contracts. Hold $L,e,h$ and the positive reservation weights fixed, with $d\geq0$ and $\rho(M_0)<1$. Let $\mathcal C(\nu;d)$ denote the infimum reservation budget required for unique full payment at the specified resource position. If $0\leq\nu\leq\widetilde\nu$ componentwise, then
\[
\mathcal C(\nu;d)\leq\mathcal C(\widetilde\nu;d).
\]
The same inequality holds for the budget infimum requiring implementation uniformly over all full-payment-feasible resource positions.
\end{corollary}

\begin{proof}[Proof of \hyperlink{th:corollary15}{Corollary 15}\nopunct]
At fixed monetary caps $K$, the canonical deficit map is
\[
T_{\nu,K}(x)=\operatorname{clip}_{[0,1]}\bigl(M_0x-d+[D_\nu M_0x-D_{\bar p}^{-1}K]^+\bigr),
\]
which increases pointwise in $\nu$. A nonzero fixed point at lower sensitivity would be postfixed for the higher-sensitivity map, forcing a nonzero fixed point there too. Hence every higher-sensitivity implementing allocation works at lower sensitivity. Trimming its caps to $\min\{K_i,\nu_i\bar z_i\}$ leaves the latter map unchanged and weakly lowers cost. Taking infima gives both the state-specific and uniform comparisons.
\end{proof}

\subsection{Contract shape at a critical affine allocation}\label{app:A.7}
\begin{proof}[Proof of \hyperlink{th:theorem8}{Theorem 8}\nopunct]
For $0\leq x\leq\mathbf1$, $0\leq M_0x\leq\tau$. The capacity bounds imply, coordinatewise,
\[
M_0x\leq A(v)x,\qquad Mx-v\leq A(v)x.
\]
The second inequality follows since $A(v)x-(Mx-v)=v\odot(\mathbf1-(M_0x)/\tau)\geq0$. Thus $T_{v,0}(x)\leq A(v)x$.

Let $x\ne\mathbf0$ be a canonical fixed point. A positive left Perron vector $l$ of the irreducible matrix $A(v)$ gives
\[
\mathbf0\leq A(v)x-x,\qquad l^\top(A(v)x-x)=0.
\]
Every coordinate difference is therefore zero. Simplicity of the Perron eigenvalue implies $x=tr$ for some $0<t\leq1$.

For a row satisfying \hyperref[eq:orig28]{(28)}, the affine value at $tr$ exceeds its baseline branch by $(\bar v_i-v_i)t\theta_i>0$, and exceeds its exhausted-capacity branch by $v_i(1-t\theta_i)>0$. Hence both canonical raw branches are strictly below $(A(v)tr)_i=tr_i\leq1$. Clipping cannot restore equality to the positive value $tr_i$. No nonzero canonical fixed point exists.

Conversely, suppose the condition fails. At $x=r$, a row with $v_i=0$ has its amplified branch equal to $(A(v)r)_i=r_i$. A row with $v_i=\bar v_i$ has its baseline branch equal to $r_i$. Any remaining row is partially supported and has $\theta_i=1$, making its exhausted-capacity branch equal to $r_i$. The other branch never exceeds $r_i$, by the initial comparison. Thus $T_{v,0}(r)=r$.

If uniqueness holds at $d=0$, any positive postfixed witness for $T_{v,d}$ would also be postfixed for $T_{v,0}$, since $d\geq0$. Monotone iteration would yield a nonzero fixed point at $d=0$, a contradiction. This proves uniform uniqueness. The affine map has $r$ as a fixed point at $d=0$.
\end{proof}

\subsection{The global commitment comparison}\label{app:A.8}
\begin{proof}[Proof of \hyperlink{th:theorem9}{Theorem 9}\nopunct]
The closed problem \hyperref[eq:orig31]{(31)} is feasible at $v=\bar v$, where $A(v)=M_0$, and attains a minimum on a compact box. Its minimum is positive because $\rho(M)>1$. At a minimiser, spectral slack would permit a small radial reduction in $v$, reducing cost while retaining feasibility. Thus every minimiser has radius one.

For any boundary vector $v$, move towards $\bar v$ by $v(t)=(1-t)v+t\bar v$, $0<t\leq1$. The matrix weakly decreases, with some strict decrease because $\rho(A(v))=1>\rho(M_0)$. Irreducibility gives $\rho(A(v(t)))<1$. Budgets converge to $w^\top v$ as $t\downarrow0$. This proves equality of the closed minimum and open affine infimum. At $d=0$, affine uniqueness holds exactly when the radius is below one. If it is at least one, a positive Perron vector scaled into the unit box is postfixed for $\operatorname{clip}_{[0,1]}(A(v)x)$.

Let $v^*$ be an optimal boundary vector satisfying \hyperref[eq:orig28]{(28)}. \hyperlink{th:theorem8}{Theorem 8} gives canonical uniqueness at $v^*$. The relative openness established in Appendix~\ref{app:C} (\hyperlink{th:corollary18}{Corollary 18}) permits a slightly smaller radial vector $\widehat v$ which remains implementing. Put $B=w^\top\widehat v<V_{\mathrm{aff}}$, proving \hyperref[eq:orig32]{(32)}.

Choose $B'$ strictly between $B$ and $V_{\mathrm{aff}}$. On the compact set $\{0\leq v\leq\bar v:w^\top v\leq B'\}$, every affine matrix has radius greater than one, bounded below by $1+\zeta$ for some $\zeta>0$. Their positive right Perron vectors, normalised to maximum one, vary continuously and have every coordinate bounded below by some $a>0$. For $0\leq d\leq\zeta a\mathbf1$, each such vector satisfies
\[
A(v)r-d\geq r.
\]
% Proof continues at the top of original PDF page 25.

It is therefore a nonzero postfixed witness for the affine deficit map. No affine budget at most $B'$ implements at these surpluses. The canonical vector $\widehat v$ implements for every $d\geq 0$ by monotonicity, proving the stated robustness.
\end{proof}

\subsection{Genericity in dense networks}\label{app:A.9}
\begin{proof}[Proof of \hyperlink{th:corollary10}{Corollary 10}\nopunct]
Put $m_i=(1+\nu_i)\tau_i$ and $P=\operatorname{diag}(\tau)^{-1}M_0$. Let $\pi>0$ be its stationary distribution, normalised by
\[\pi^\top P=\pi^\top,\qquad \pi^\top\mathbf 1=1.\]
Exclude four relatively closed events: some $m_i=1$; a capacity-box vertex has $\rho(A)=1$; for some column $j$ all ratios
\[R_{ij}=\frac{m_i-1}{(1+\nu_i)(M_0)_{ij}}=\frac{1-1/m_i}{P_{ij}},\qquad i\ne j,\]
coincide; or $w^\top P=w^\top$. We first show that outside these events every affine minimiser satisfies \hyperref[eq:orig28]{(28)}.

Every minimiser is critical by \hyperlink{th:theorem9}{Theorem 9}. It has a partially supported bank, since critical vertices were excluded. Suppose the criterion fails, with normalised Perron vector $r$. At a partial row $i$, $\theta_i=\sum_{j\ne i}P_{ij}r_j=1$. All weights are positive, so $r_j=1$ for every $j\ne i$. If $r$ is nonconstant, $r_i<1$ and $\theta_j<1$ for every $j\ne i$. Those rows cannot be partial. Nor can they be fully neutralised, which would require $1=r_j=(M_0r)_j\leq\tau_j<1$. Hence they are unsupported, and their Perron equations imply
\[1=m_j-(1+\nu_j)(M_0)_{ji}(1-r_i),\qquad R_{ji}=1-r_i.\]
This is an excluded column-ratio coincidence.

If $r=\mathbf 1$, every residual row sum is one, so $v_i=m_i-1\geq0$. Excluding $m_i=1$ forces $m_i>1$ at every bank, even though the regime permits smaller amplified row sums. These capacities are interior: $0<m_i-1<m_i-\tau_i=\bar v_i$. Here $A=P$ and differentiation of its simple Perron root gives
\[\partial_{v_i}\rho(A)=-\pi_i.\]
The active spectral constraint has nonzero gradient. Necessary Lagrange conditions for an interior optimum therefore require $w=\lambda\pi$ for some $\lambda>0$, equivalently $w^\top P=w^\top$, another excluded event. \hyperlink{th:theorem9}{Theorem 9} now gives the saving.

For the topology and measure claim, use coordinates $(\tau,m,P)$ with $0<\tau_i<1$, $m_i>\tau_i$, positive zero-diagonal row-stochastic $P$, and $\rho(\operatorname{diag}(m)P)>1$. This is an open domain of dimension $n^2$, related analytically and bijectively to the independent off-diagonal entries of $M_0$ and the $n$ confidence coefficients. The reference measure is Lebesgue measure in those independent coordinates.

Each of the four exceptional events defining $E_w$ is relatively closed. The row equalities are hypersurfaces. At a mixed box vertex write $A_U=\operatorname{diag}(a)P$, where $a_i=m_i$ on unsupported rows $U$ and $a_i=\tau_i$ otherwise. For any $i\in U$, positive left and right Perron vectors give
\[\partial_{m_i}\rho(A_U)=\frac{l_i(Pr)_i}{l^\top r}>0.\]
Thus its level one is locally a regular hypersurface. The fully supported and unsupported vertices have no level-one point in this regime. There are finitely many vertices.

For a column $j$, choose distinct $i,k\ne j$. Its coincidence event lies in $F_j=R_{ij}-R_{kj}=0$, and
\[\partial_{m_i}F_j=\frac{1}{m_i^2P_{ij}}>0.\]
It too is contained in a regular local hypersurface. For fixed $w$, stationarity is a proper affine constraint. The permitted perturbation $P_{ij}\mapsto P_{ij}+\varepsilon$, $P_{ik}\mapsto P_{ik}-\varepsilon$ shifts $w_i\varepsilon$ from coordinate $k$ to coordinate $j$ of $w^\top P$. This is why $n\geq3$ is material.

Local hypersurfaces and proper affine subspaces are null. A countable cover by coordinate charts establishes nullity throughout the domain. The union of the four events is relatively closed and null, hence nowhere dense. The coordinate change and its inverse are locally Lipschitz, so these conclusions transfer to $(M_0,\nu)$ for each fixed $w$.

The regime is financially realisable. Set $\bar p=(I-M_0^\top)^{-1}\mathbf 1$, $L_{ji}=\bar p_i(M_0)_{ij}$ and $k_i=w_i/\bar p_i$. Assign each debtor's positive residual obligation to a pure creditor. For fixed nominal obligations, genericity holds on any nonempty open subset with $M_0^\top\bar p<\bar p$.
\end{proof}

\textit{Near the feedback threshold.} Take $M_0=\tau P$ with $0<\tau<1$ and $\nu_i=(1+\varepsilon)/\tau-1$. Then $A(\varepsilon\mathbf 1)=P$ and $0\leq V_{\rm aff}-V_{\rm can}\leq V_{\rm aff}\leq\varepsilon\sum_iw_i\to0$ as $\varepsilon\downarrow0$.

\subsection{Strict savings on fixed sparse cycles}\label{app:A.10}
\begin{corollary}[Open sparse-cycle families]\hypertarget{th:corollary16}{}
For every $n\geq3$, there is a nonempty open family, relative to the fixed directed $n$-cycle support, of heterogeneous financial primitives and positive reservation weights with $V_{\rm can}<V_{\rm aff}$. Every bank can have a mechanical row sum below one and an amplified row sum above one.
\end{corollary}

\begin{proof}[Proof\nopunct]
Write the mechanical and amplified row coefficients as $b_i,m_i$ and the affine residual coefficients as $g_i=m_i-v_i$. The affine closed infimum minimises $\sum_iw_i(m_i-g_i)$ on $b_i\leq g_i\leq m_i$, $\prod_i g_i\leq1$. The product binds. In logarithmic coordinates the objective being maximised is convex on a box section, so a maximiser has at most one coefficient away from its bounds.

For odd $n=2k+1$, choose $b_i=1/2$, $m_i=2$ and $w_i=1$. The vertices have $k$ coefficients each of $2$ and $1/2$, and one coefficient $1$. Hence $\mathcal V_{\rm aff}=3k/2+1$. Arrange $k$ pairs and one partially supported row around the cycle: along deficit propagation each pair passes first through an unsupported row and then a fully neutralised row, with caps $0$ and $3/2$; the partial row has cap $3/5$. Each pair composes to $t\mapsto\frac12\min\{2t,1\}=\min\{t,1/2\}$. If $t$ is the partial row's deficit, its response is bounded by
\[\operatorname{clip}_{[0,1]}\!\left(\max\left\{\tfrac12\min(t,\tfrac12),2\min(t,\tfrac12)-\tfrac35\right\}\right)\leq\tfrac45t.\]
Only zero is fixed, at cost $3k/2+3/5<\mathcal V_{\rm aff}$.

For even $n=2k+2$, insert one unsupported bank immediately before the partial bank along deficit propagation, with $b=99/100$, $m=21/20$, hence $\nu=2/33>0$. The partial bank's incoming deficit is at most $(21/20)\min(t,1/2)$; the analogous response is at most $9t/10$. The same cap budget implements. Holding the extra affine coefficient $u\in[99/100,21/20]$ fixed, the largest sum of core coefficients is $5k/2+1/u$. Maximising $u+1/u$ selects $u=21/20$, giving $\mathcal V_{\rm aff}=3k/2+22/21>3k/2+3/5$.

These strict gaps persist under heterogeneous perturbations on the same support. Keep each cap at its reference fraction of the useful cap. Canonical uniqueness is jointly open: along any convergent sequence of failures, one finite support--anchor--branch certificate repeats and its compact witness box gives a limiting failure. The affine value is continuous: compact attenuation cubes give lower semicontinuity, and moving an optimum slightly towards full neutralisation gives a strictly feasible nearby comparator for upper semicontinuity. Costs vary continuously as well. This proves the relative open-family assertion for each size.
\end{proof}

\subsection{Exact three-bank budgets and an equality case}\label{app:A.11}
\begin{proof}[Proof of \hyperlink{th:proposition11}{Proposition 11}\nopunct]
Write the affine cycle coefficients as $g_i=2-v_i\in[1/2,2]$. Its radius is $(g_1g_2g_3)^{1/3}$. By \hyperref[eq:orig31]{(31)}, minimising capacity is equivalent to maximising $\sum_i g_i$ subject to $g_1g_2g_3\leq1$. The product constraint binds at a maximum. In variables $z_i=\log g_i$, the feasible boundary is the hexagon $\sum_i z_i=0$, $|z_i|\leq\log2$. The convex function $\sum_i\exp(z_i)$ attains a maximum at a vertex; the vertices are permutations of $(-\log2,0,\log2)$. Thus the maximum coefficient sum is $1/2+1+2=7/2$, and the capacity infimum is $6-7/2=5/2$.

For canonical caps $(3/2,0,1/2+\eta)$, put $t=x_3$. At any fixed point $x_2=\min\{2t,1\}$ and $x_1=x_2/2=\min\{t,1/2\}$. If $0<t\leq1/2$, both branches of the third response, $t/2$ and $2t-1/2-\eta$, are strictly below $t$. If $t\geq1/2$, they are $1/4$ and $1/2-\eta$, again below $t$. Hence only zero is fixed. These caps implement uniformly and approach total capacity $2$.

Conversely let $0\leq v_i\leq3/2$ with $\sum_iv_i\leq2$. If $v=0$, all-one deficit is fixed. Otherwise put
\[x=\frac17\begin{pmatrix}v_1+2v_2+4v_3\\4v_1+v_2+2v_3\\2v_1+4v_2+v_3\end{pmatrix}.\]
Every entry is positive and at most one: each numerator is at most $4(3/2)+2(1/2)=7$. Since $M^3=8I$, $(M-I)x=v$, and $x=\operatorname{clip}_{[0,1]}(Mx-v)$. The canonical deficit map dominates this cash-shift map, making $x$ a nonzero canonical postfixed witness. A lower equilibrium survives. This proves the matching lower bound $2$. Openness, or the strict construction above, excludes attainment of that infimum; the affine infimum also requires a strict radius below one.
\end{proof}

For \hyperref[eq:orig36]{(36)}, the amplified coefficients are $12/5$ and $3/5$. A cash shift with the same caps has a nonzero deficit exactly when $v_1+(12/5)v_2\leq11/25$: the second deficit is $[(3/5)x_1-v_2]^+$, and the endpoint $x_1=1$ decides the positive fixed-point condition. Any canonical allocation of cost at most $11/60$ satisfies that inequality and therefore retains a lower equilibrium. Conversely $v_1=0$ and $v_2>11/60$ arbitrarily close to the boundary implement canonically. Indeed the second response is strictly below $5/12$, so the first equation gives $x_1=(12/5)x_2$. Both branches $x_1/5$ and $3x_1/5-v_2$ are strictly below $(5/12)x_1$ for $0<x_1\leq1$ and $v_2>11/60$, a contradiction to positive fixedness. The same caps give affine radius below one. Both global infima consequently equal $11/60$.

\subsection{Positive-price target replication}\label{app:A.12}
\begin{proof}[Proof of \hyperlink{th:corollary12}{Corollary 12}\nopunct]
Keep the successful target $T_i(\Delta)=h_i+[\nu_i\Delta-\widehat K_i]^+$. Its inverse entitlement at a regular price is
\begin{equation}\label{eq:orig48}\ell_i^\gamma(\Delta)=\kappa_i\bar G_i^{-1}\!\left(\frac{\delta_i-\gamma_i\bar G_i(T_i/\kappa_i)}{\chi_i-\gamma_i}\right)-T_i.\end{equation}
Since $h_i\leq T_i\leq\kappa_ic_i$, the inverse argument is in $(0,\delta_i/\chi_i]$ and the line is finite, nonnegative and continuous. Substitution into \hyperref[eq:orig15]{(15)} gives exactly the reserve target $T_i$, preserving repayment at every resource vector. At $\Delta=0$ it vanishes. At zero price it equals $\min\{\widehat K_i,\nu_i\Delta\}$.

For supported banks, $\bar G_i(T_i/\kappa_i)\leq\sigma_i$ and $t_i<\delta_i/\chi_i\leq\sigma_i$. Thus $\Gamma_i>0$, and the stated price bound gives
\[Q_i=\frac{\delta_i-\gamma_i\bar G_i(T_i/\kappa_i)}{\chi_i-\gamma_i}\geq\frac{\delta_i-\gamma_i\sigma_i}{\chi_i-\gamma_i}\geq t_i.\]
The inverse survival decreases, whence
\[\ell_i^\gamma(\Delta)\leq\kappa_i\left(c_i+\frac{\varepsilon_i}{\kappa_i^{\max}}\right)-T_i\leq\ell_i^0(\Delta)+\varepsilon_i\leq\widehat K_i+\varepsilon_i.\]
At an unsupported bank $T_i=\kappa_ic_i$, so the replica is identically zero at every regular price. It therefore fits within the prescribed caps and implements uniformly; \hyperlink{th:theorem6}{Theorem 6} gives the same property for their canonical envelopes. Redundant caps may be trimmed.

For a fixed affine reserve target $T_i^\alpha$, let $Q_i^\alpha$ denote the argument of $\bar G_i^{-1}$ in \hyperref[eq:orig50]{(50)}.
\[\partial_{\gamma_i}Q_i^\alpha=\frac{\delta_i-\chi_i\bar G_i(T_i^\alpha/\kappa_i)}{(\chi_i-\gamma_i)^2}\leq0.\]
Required capacity is nondecreasing in price while the repayment map is unchanged, so $\mathcal V_{\rm aff}(\gamma)\geq\mathcal V_{\rm aff}(0)\geq\underline B$. The allowance inequality proves \hyperref[eq:orig38]{(38)}. This argument also applies at each specified surplus vector, establishing the stated joint robustness when $\underline B$ is a uniform lower bound there.
\end{proof}

\subsection{The price limit}\label{app:A.13}
\begin{proof}[Proof of \hyperlink{th:proposition7}{Proposition 7}\nopunct]
To hold desired reserves at most $h$ at a given $\Delta$ requires $F(h;\kappa,\ell)\leq\delta$. At finite $\ell$, $\bar G((h+\ell)/\kappa)>0$, so this is possible exactly when $\gamma\bar G(h/\kappa)<\delta$, unless the baseline already satisfies it with $\ell=0$. Here $\bar G(h/\kappa)\geq\bar G(c)=\delta/\chi$, and the increasing shortfall makes the strictest condition $\gamma\sigma<\delta$ at $\kappa^{\max}$. Equality in $F(h)=\delta$ gives the smallest line, which increases with $\kappa$ and is largest at $\kappa^{\max}$. This proves \hyperref[eq:orig21]{(21)} and necessity and sufficiency over the entire interval. For $\zeta_\gamma=(\delta-\gamma\sigma)/(\chi-\gamma)$,
\[\frac{\partial\zeta_\gamma}{\partial\gamma}=\frac{\delta-\chi\sigma}{(\chi-\gamma)^2}<0,\]
since $\psi\bar z>0$ implies $\sigma>\bar G(c)=\delta/\chi$. Inverse survival is strictly decreasing, so capacity strictly increases with price. As $\gamma\uparrow\delta/\sigma<\chi$, $\zeta_\gamma\downarrow0$ and inverse survival diverges. At zero usage price the neutralising line is $\ell^N=\nu\Delta$.
\end{proof}

\subsection{The cycle programme and the sharp cost test}\label{app:A.14}
\begin{proof}[Proof of \hyperlink{th:theorem13}{Theorem 13}\nopunct]
For $i\geq2$, upper clipping is inactive and the response is $\phi_i(t)=\max\{0,\beta_it-d_i,m_it-d_i-K_i\}$. These maps are increasing and convex and vanish at zero. For fixed $K$, define the actual clamped responses by $\widehat x_1(t)=t$ and $\widehat x_i(t)=\phi_i(\widehat x_{i-1}(t))$ for $i\geq2$. Composing them with the root's positive-part response before upper clipping gives a scalar map $F_K$. It is convex, increasing and satisfies $F_K(0)=0$. Thus $F_K(1)<1$ implies $F_K(t)\leq tF_K(1)<t$ for $t>0$, while $F_K(1)\geq1$ gives a root-one lower equilibrium after clipping. Its mechanical endpoint is below one, so uniqueness is exactly
\begin{equation}\label{eq:orig49}m_1\widehat x_n(1)-d_1-K_1<1.\end{equation}
Any implementing allocation is feasible for \hyperref[eq:orig41]{(41)} using its actual endpoint. Conversely the programme's $q$ dominates the actual endpoint by induction. A strict root inequality therefore implements; at equality increase $K_1$ arbitrarily little. This is possible unless $K_1=m_1-\beta_1$, but then the root is already bounded by $\beta_1-d_1<1$. Complete neutralisation makes the compact programme feasible. Its minimum equals the implementation infimum, including cases with inactive passive endpoints. The baseline fails by $A_m>0$, so openness excludes attainment by a uniquely implementing vector.

For the relaxed comparison, assume $h_n>A_m/m_1$. For cash injections of amounts $K_i$, expand the passive responses $[m_ix_{i-1}-d_i-K_i]^+$ around the cycle. Branches cut short by zero have nonpositive constants; only the untruncated branch can reach one at the root. Unique cash implementation is exactly
\[\sum_iG_iK_i>A_m,\qquad G_1=1,\quad G_i=m_1\prod_{j=i+1}^nm_j.\]
The unique largest coefficient is $G_n=m_1>1$. The closed cash budget minimum is therefore $\mathcal C_0=A_m/m_1$, uniquely at $K_n=\mathcal C_0$ and $K_i=0$ for $i\ne n$. Every facility is dominated in repayment by cash of the same caps; the invariant-interval argument makes this a necessary lower bound even for nonmonotone continuous facilities. For $\mathcal C_0<K_n<\min\{h_n,m_n\}$, the relaxed line $\min\{K_n,(1+\nu_n)\Delta\}$ replicates the bank-$n$ cash shift and has zero healthy entitlement. Such caps exist since $\mathcal C_0=\widetilde y_n-(1+d_1)/m_1<m_n$. This proves the relaxed infimum and the concentration bound \hyperref[eq:orig44]{(44)}.

At this cash-minimal allocation, unsupported passive endpoints up to $n-1$ equal $\widetilde y_i$. The last actual endpoint is
\[\widehat x_n(1)=\max\left\{\beta_n\widetilde y_{n-1}-d_n,\frac{1+d_1}{m_1}\right\}.\]
Thus this unique cash-minimal vector is feasible in the closed mandated programme exactly when $m_1(\beta_n\widetilde y_{n-1}-d_n)\leq1+d_1$. In that case $C_h=C_0$ and $C_0\leq(m_n-\beta_n)\widetilde y_{n-1}$, so its cap is useful. Otherwise compactness and uniqueness of the cash minimum force $C_h>C_0$. Subtracting the two thresholds gives \hyperref[eq:orig43]{(43)}. At equality an arbitrarily small root cap makes implementation strict, even if more credit at bank $n$ alone cannot.
\end{proof}

For \hyperref[eq:orig45]{(45)}, the constraints imply $K_2\geq0.79-q_2$, $K_3\geq0.9q_2-0.01-q_3$, $q_3\geq0.8q_2-0.01$ and $q_3\leq(K_1+1.01)/2$. Consequently
\[\sum_iK_i\geq K_1+0.78-0.1q_2-q_3\geq0.210625+0.4375K_1\geq0.210625.\]
The displayed allocation and endpoint meet this bound, proving the exact value analytically.

\paragraph{A closed-form subcase.} The general programme in \hyperlink{th:theorem13}{Theorem 13} admits a closed form when the path with neutralised passive feedback has positive root excess. With equal mechanical coefficients $\beta_i=\beta$, this requires $\nu_1>\beta^{-n}-1$, so the necessary amplification rises with cycle length.

When $y_1=1$, $y_i=\beta_i y_{i-1}-d_i$ and $A=m_1y_n-1-d_1>0$, the programme reduces to
\[K_1^h=A,\quad K_i^h=(m_i-\beta_i)y_{i-1},\qquad \mathcal C_h=A+\sum_{i=2}^n(m_i-\beta_i)y_{i-1}.\]
To see global minimality, put $t_i=q_i-y_i$, $t_1=0$, and $u_i=t_i-\beta_i t_{i-1}\geq0$. The constraints give $K_1\geq A+m_1t_n$ and $K_i\geq(m_i-\beta_i)y_{i-1}-u_i$. Summing bounds the cost excess by $\sum_{j=2}^nu_j(m_1\prod_{\ell=j+1}^n\beta_\ell-1)\geq0$. Every bracket is positive since $A>0$. Equality forces the displayed allocation.

\subsection{Exact positive-price infima in the pair}\label{app:A.15}
\begin{proof}[Proof of \hyperlink{th:corollary14}{Corollary 14}\nopunct]
For bank 1, write $\kappa=\omega+\psi\Delta$. Under exponential funding and a constant line $K$,
\[H_1^{\rm const}(\Delta;K)=\left[\kappa\log\frac{\gamma+(\chi-\gamma)e^{-K/\kappa}}{\delta}\right]^+.\]
The right-hand side is convex in $\kappa$: its untruncated expression is the perspective of the convex log-sum-exp function. Since $\kappa$ is affine in $\Delta$, $H_1^{\rm can}(\Delta;K)=\max\{h,H_1^{\rm const}(\Delta;K)\}$ is convex in $\Delta$. A nonzero equilibrium has $t=x_1>d_2/b$ and $x_2=bt-d_2$. On $[d_2/b,1]$ its scalar composition before clipping is
\[g_K(t)=a(bt-d_2)-d_1+H_1^{\rm can}(a(bt-d_2);K)-h.\]
It is convex and $g_K(d_2/b)-d_2/b=-d_1-d_2/b\leq0$. Thus it is below the diagonal at every positive candidate exactly when $g_K(1)<1$; otherwise $(1,b_d)$ is a lower fixed deficit. Since $R_*>h$, this endpoint condition is equivalent to
\[\gamma e^{-R_*/\kappa_*}+(\chi-\gamma)e^{-(R_*+K)/\kappa_*}<\delta,\]
or $K>\mathcal L_\gamma(\kappa_*,R_*)$. The threshold is positive because $\kappa_*c-R_*=A>0$, finite since $\gamma<\delta$, and below the useful neutralising cap because $R_*>h$. Canonical implementation equivalence makes this the infimum over the full admissible class.

An affine reserve target makes full payment unique exactly when $\alpha>\alpha^*=A/(\nu ab_d)\in(0,1)$. The required maximum line is increasing in $\alpha$ and occurs at $\Delta=a$. Its exact infimum is therefore $L_\gamma(\kappa^{\max},T^*)$. At the adverse shortfall $\Delta=ab_d$, the critical affine target equals $R^*$, so its entitlement there is exactly $K_{\rm can}(\gamma)$. Its maximum at $a>ab_d$ is strictly larger. This proves the gap for every regular price. At equality each class retains the stated lower equilibrium. The standing claim follows by checking the worst surplus $d=0$.
\end{proof}

\clearpage
\suppressfloats[t]
\section{The linear-attenuation benchmark}\label{app:B}
For the proportional-response benchmark, fix $\alpha_i\in[0,1]$ and target $T_i^\alpha(\Delta)=h_i+(1-\alpha_i)\nu_i\Delta$. Under the regular price regime the unique entitlement implementing this target is
\begin{equation}\label{eq:orig50}\ell_i^\alpha(\Delta)=\kappa_i(\Delta)\bar G_i^{-1}\!\left(\frac{\delta_i-\gamma_i\bar G_i(T_i^\alpha(\Delta)/\kappa_i(\Delta))}{\chi_i-\gamma_i}\right)-T_i^\alpha(\Delta).\end{equation}
The line is finite, nonnegative and nondecreasing in $\alpha_i$ and $\Delta$, with maximum at $\bar z_i$. It is zero at $\Delta=0$ and induces the matrix
\[M^\alpha=[I+D_{(1-\alpha)\odot\nu}]M_0.\]
At zero usage price it simplifies to $\ell_i^\alpha(\Delta)=\alpha_i\nu_i\Delta$. At the same cap $K_i=\ell_i^\alpha(\bar z_i)$, the canonical line weakly dominates it. If $0<\alpha_i<1$ and $\nu_i\bar z_i>0$, domination is strict at every $0<\Delta<\bar z_i$: the linear-target line is strictly below both its cap and the neutralising line there. Payments can still coincide where clipping binds. \hyperlink{th:corollary14}{Corollary 14} establishes a strict implementation-budget consequence.

To obtain \hyperref[eq:orig50]{(50)}, solve $F_i(T_i^\alpha;\kappa_i,\ell)=\delta_i$ using \hyperref[eq:orig15]{(15)}. Strict monotonicity gives uniqueness. Suppress the index and put $r^\alpha=T^\alpha/\kappa=c[(1-\alpha)+\alpha\omega/\kappa]$. As $\Delta$ or $\alpha$ rises, $r^\alpha$ and $(\delta-\gamma\bar G(r^\alpha))/(\chi-\gamma)$ are nonincreasing. The inverse-survival value is nondecreasing. The entitlement is $\kappa$ times the nonnegative

% Reconstructed from PDF pages 31--36. Continues Appendix~\ref{app:B} mid-sentence.
difference between that value and $r^\alpha$, so it is nondecreasing in $\alpha$ and $\Delta$. For $\nu>0$, $T^\alpha>h$ at positive shortfalls when $\alpha<1$, and $\ell^\alpha$ is strictly increasing up to its maximum when $\alpha>0$.

\section{Finite verification of lower equilibria}\label{app:C}
\hyperlink{th:lemma17}{Lemma 17} combines the postfixed-point characterisation of \hyperlink{bib:tarski1955}{Tarski (1955)} with a finite disjunction of linear systems, as used in complementarity programming (\hyperlink{bib:yu2019}{Yu et al. 2019}).

\begin{lemma}[A finite max-affine verification test]\hypertarget{th:lemma17}{}
Consider $T:[0,1]^n\to[0,1]^n$ with
\[
T_i(x)=\operatorname{clip}_{[0,1]}\left(\max_{a\in\mathcal J_i}\{m_{ia}^{\top}x-b_{ia}\}\right),\qquad m_{ia}\geq 0,\quad b_{ia}\geq 0,
\]
where every $\mathcal J_i$ is nonempty and finite. There is a nonzero fixed point if and only if some nonempty support $S$, anchor $j\in S$, and choice $a_i\in\mathcal J_i$ for each $i\in S$ admit

\begin{equation}\label{eq:orig51}
0\leq y\leq\mathbf 1_S,\qquad y_j=1,\qquad (N_{SS}-I)y\geq b_S,
\end{equation}
where row $i$ of $N$ is $m_{ia_i}^{\top}$ and $(b_S)_i=b_{ia_i}$.
\end{lemma}
\begin{proof}[Proof\nopunct]
Given a nonzero fixed point, take its positive support and a branch attaining the maximum in every positive coordinate. Even with upper clipping, $(N_{SS}-I)x_S\geq b_S$. Divide by the largest positive coordinate, at most one. Nonnegativity of $b_S$ gives \hyperref[eq:orig51]{(51)}. Conversely extend a certificate witness by zeros. On its positive coordinates the selected branch is at least the witness; on zero coordinates postfixedness is automatic. Thus $y\leq T(y)$ and $y\ne0$. Monotone iteration increases to a nonzero fixed point by continuity.
\end{proof}

For canonical contracts choose the two rows $(M_0)_{i\cdot}$ and $M_{i\cdot}$, with intercepts $d_i$ and $d_i+v_i$. Writing $\iota_i\in\{0,1\}$ for that choice, extending it by zero outside $S$, and setting $N^\iota=\operatorname{diag}(1+\iota_i\nu_i)M_0$, the test becomes
\begin{equation}\label{eq:orig52}
0\leq y\leq\mathbf 1_S,\qquad y_j=1,\qquad (N^\iota_{SS}-I)y\geq d_S+\iota_S\odot v_S.
\end{equation}
It has at most $2n3^{n-1}$ support--anchor--branch systems. For date-0 cash injections $u\geq0$, the deficit map is instead $\operatorname{clip}_{[0,1]}(Mx-d-D_{\bar p}^{-1}u)$, and the one-branch test is
\begin{equation}\label{eq:orig53}
0\leq y\leq\mathbf 1_S,\qquad y_j=1,\qquad (M_{SS}-I)y\geq d_S+(D_{\bar p}^{-1}u)_S,
\end{equation}
with $n2^{n-1}$ potential systems. The tests detect interior and partial freezes for a specified capacity vector or cash injection.

\begin{corollary}[Openness and commitment-budget infima]\hypertarget{th:corollary18}{}
Suppose $d\geq0$ and $\rho(M_0)<1$. At zero usage prices, canonical cap vectors implementing full payment uniquely form a nonempty, upward-closed, relatively open subset of $\mathbb R_+^n$. The analogous statements hold for cash injections. If the baseline has another equilibrium and all budget weights are positive, the respective finite budget infimum is not attained by any implementing allocation.
\end{corollary}
\begin{proof}[Proof\nopunct]
For a fixed support, anchor and branch, compactness of the witness box makes the set of policy vectors admitting a certificate closed: along convergent policy vectors, pass to a convergent witness subsequence. The finite union is closed, so unique implementation is relatively open. Raising caps or injections only makes the relevant certificate inequalities harder to satisfy, giving upward closure. Complete neutralisation supplies feasible canonical caps; sufficiently large cash injections make every bank pay in full at every profile. If zero policy fails, every implementing vector is nonzero. Relative openness permits a small radial reduction preserving implementation and strictly lowering a positive linear budget. Restricting useful canonical caps to $0\leq v\leq\bar v$ does not affect that argument, since radial reduction stays inside the box.
\end{proof}

The normalisation requires nonnegative intercept offsets $b$, which follow here from full-payment feasibility and nonnegative support. For reserve-preserving commitments, the finite tests use the zero-price max-affine map. The author version of \hyperlink{bib:massai2022}{Massai et al. (2022, Remark 9)} gives a scalar example with a strict uniqueness threshold.

\section{Deferred principal and terminal settlement}\label{app:D}
We adopt the terminal settlement accounting of \hyperlink{bib:elkaissi2026}{El Kaissi (2026)}. Cash used for interim funding is restored and facility principal is repaid before date 1. Let $X_i\geq0$ be continuation cash in addition to restored reserves. Conditional on counterparty repayments, its law is independent of bank $i$'s own early payment. At the final cut-off,
\begin{equation}\label{eq:orig54}
A_i^1=\bar p_i-p_i,\qquad Q_i^1=\min\{A_i^1,R_i+X_i\},\qquad D_i^1=A_i^1-Q_i^1.
\end{equation}
The separate pledge $C_i^{\mathrm{pledge}}$ pays interest $I_i^1=k_i^{\mathrm{late}}A_i^1$ in full, and its unused balance returns to the debtor. Creditor $j$ receives the share $L_{ij}/\bar p_i$ of late principal and interest and bears that share of the principal loss. Late receipts are excluded from the same-round cash budget. Substitution of $R_i=a_i-p_i$ into \hyperref[eq:orig54]{(54)} yields
\begin{equation}\label{eq:orig55}
p_i+Q_i^1=\min\{\bar p_i,a_i+X_i\},\qquad D_i^1=[\bar p_i-a_i-X_i]^+.
\end{equation}
Holding counterparties' actions fixed, own early payment leaves total principal paid and principal loss invariant. Total cash paid to creditors includes the late interest $I_i^1$.

Equation \hyperref[eq:orig55]{(55)} separates early settlement delay from terminal default. An integrable penalty on $D_i^1$ leaves the best response unchanged. Incoming late interest is fixed under a unilateral deviation. Higher counterparty payments reduce interest received and, at a given $X_i$, weakly reduce principal loss through higher $a_i$. A freeze can end with full settlement if continuation cash suffices.

\section{Incremental-risk eligibility and the zero-price contract problem}\label{app:E}
At zero usage prices, limiting eligible coverage to incremental funding needs preserves ordinary self-insurance and reproduces the capacity problem for the deterministic entitlements in Section~\ref{sec:III}.

\begin{proposition}[Eligible coverage and capacity-design equivalence]\hypertarget{th:proposition19}{}
Suppose $0<\delta_i<\chi_i$ and usage prices are zero. Separate funding need into ordinary and incremental components $\omega_iY_i$ and $\psi_i\Delta_iY_i$. At capacity $K_i$, an eligible coverage entitlement is any continuous function $f_i(y,\Delta)$, independent of the bank's own payment and reserves, satisfying
\[
0\leq f_i(y,\Delta)\leq\min\{K_i,\psi_i\Delta y\}.
\]
Actual credit is $D_i=\min\{(\kappa_iY_i-R_i)^+,f_i(Y_i,\Delta_i)\}$. Under \hyperlink{th:assumption1}{Assumption 1} and the maintained funding timing:
\begin{enumerate}
\item[(i)] Every eligible contract has a unique, continuous desired-reserve target at least $h_i$, and a continuous repayment response.
\item[(ii)] Full eligible coverage $f_i^K(y,\Delta)=\min\{K_i,\psi_i\Delta y\}$ minimises desired reserves and maximises repayment at every counterparty profile. Its reserve target is exactly
\[
H_i^{\mathrm{can}}(\Delta;K_i)=\max\{\omega_ic_i,\kappa_ic_i-K_i\}=h_i+[\nu_i\Delta-K_i]^+.
\]
\item[(iii)] If full payment is baseline-feasible, some eligible contract with caps $K$ implements it uniquely if and only if $f^K$ does. Therefore optimisation over eligible coverage and the main zero-price capacity problem have identical implementation feasibility and budget infima. All eligible contracts have zero lending at full payment.
\end{enumerate}
\end{proposition}

\begin{proof}[Proof\nopunct]
Suppress the bank index. Uncovered funding equals $(X_f-R)^+$, where $X_f=\kappa Y-f(Y,\Delta)\geq\omega Y$. For fixed $\Delta$, the continuous function $X_f(y)$ starts at zero and tends to infinity. Every open positive interval therefore has a nonempty open preimage and strictly positive probability under $Y$. Consequently $\delta R+\chi\mathbb E[(X_f-R)^+]$ is strictly convex, even if $X_f$ has atoms. Its unique minimiser is the critical quantile of $X_f$ at level $1-\delta/\chi$; the appropriate marginal condition is
\[
\chi\Pr(X_f>H_f)\leq\delta\leq\chi\Pr(X_f\geq H_f).
\]
Stochastic ordering gives $H_f\geq h$ from $X_f\geq\omega Y$. The objective is jointly continuous by dominated convergence, and its minimiser is uniformly bounded by $\chi\kappa_{\max}\mathbb E[Y]/\delta$, where $\kappa_{\max}=\omega+\psi\bar z$. Berge's theorem therefore gives a continuous reserve target; projecting it onto feasible reserves gives the continuous repayment response.

The largest eligible coverage minimises $X_f$ pointwise, so its critical quantile is smallest. For that contract,
\[
X_{f^K}=\max\{\kappa Y-K,\omega Y\},
\]
whose quantile is $\max\{\kappa c-K,\omega c\}$. This gives the canonical response and its isotonicity. Every alternative response is continuous and dominated by it. The invariant-order-interval argument of \hyperlink{th:theorem6}{Theorem 6} proves implementation equivalence. Finally, at $\Delta=0$ the eligibility bound forces $f=0$ state by state, so no credit is drawn at full payment.
\end{proof}

The affine benchmark also has an eligible-coverage interpretation. For $\alpha_i\in[0,1]$ and $K_i=\alpha_i\nu_i\bar z_i$, capped coinsurance
\[
f_i^\alpha(y,\Delta)=\min\{K_i,\alpha_i\psi_i\Delta y\}
\]
leaves adjusted need $\max\{\kappa_iY_i-K_i,[\omega_i+(1-\alpha_i)\psi_i\Delta_i]Y_i\}$. Its reserve target is
\[
\max\{\kappa_ic_i-K_i,h_i+(1-\alpha_i)\nu_i\Delta_i\}=h_i+(1-\alpha_i)\nu_i\Delta_i,
\]
because $\Delta_i\leq\bar z_i$. Thus both zero-price benchmark classes have an eligible-coverage interpretation. In the affine benchmark the maximum capacity is tied to the coinsurance rate by $K_i=\alpha_i\nu_i\bar z_i$.

Eligibility uses verifiable incremental funding need, observed directly or computed from $Y_i$ and the funding primitives, alongside incoming shortfalls. Realised draws and off-equilibrium payoffs can vary with the contract. At zero usage prices, eligible coverage and deterministic entitlements implement full payment uniquely at the same cap vectors and yield identical capacity infima.

\end{document}